\documentclass[11pt,letterpaper]{article}

\newif\iffull
\fulltrue
\usepackage[letterpaper, top=1in, bottom=1in, left=1in, right=1.0in, includefoot, marginparwidth=60pt]{geometry}
\usepackage{graphicx}
\usepackage[T1]{fontenc}
\usepackage[english]{babel}
\usepackage{lmodern} 
\usepackage{microtype}
\usepackage[dvipsnames]{xcolor}
\usepackage[
plainpages = true,
pdfpagelabels,
hyperfootnotes=true,
pdfstartview =,
bookmarks=true,
bookmarksopen = true,
bookmarksnumbered = true,
breaklinks = true,
hyperfigures,
pagebackref,
urlcolor = black,
anchorcolor = green,
hyperindex = true,
colorlinks = true,
linkcolor = blue,
citecolor = teal
]{hyperref}
\usepackage{amsfonts}
\usepackage{amsmath}
\usepackage{amsthm}
\usepackage{mathtools}
\usepackage[normalem]{ulem}
\usepackage{todonotes}
\usepackage{graphicx}
\usepackage{subcaption}
\usepackage{placeins}
\usepackage[export]{adjustbox}
\usepackage{soul}
\usepackage{xspace}
\usepackage{enumitem}
\usepackage[utf8]{inputenc}
\usepackage{tcolorbox}
\tcbuselibrary{skins}
\usepackage{booktabs}
\usepackage{tabularx}
\usepackage{makecell}
\usepackage{multirow}
\usepackage{thm-restate}
\usepackage{cleveref}
\setlist[description]{
    labelindent = 0.5cm,
    leftmargin=0.8cm,
    format=\textcolor{black},
    itemsep=5pt,               
    font=\normalfont\bfseries\color{black},
}
\usepackage[normalem]{ulem}
\usepackage{authblk}
\usepackage{twemojis}

\newtheorem{proposition}{Proposition}
\newtheorem{theorem}{Theorem}
\newtheorem{corollary}{Corollary}
\newtheorem{lemma}{Lemma}
\newtheorem{observation}{Observation}
\newtheorem{claim}{Claim}
\newenvironment{cproof}{\proof[Proof of claim]}{\endproof}

\def\dist{\mathrm{dist}}
\def\MST{\mathrm{MST}}
\def\O{\mathcal{O}}
\def\cellneigh{N_{\mathrm{cell}}}

\newcommand{\fanote}[1]{\todo[inline, color=violet!15]{Fa: #1}}

\newcommand{\kirill}[1]{\todo[inline, color=red!20, inline]{Kirill: #1}}

\newcommand{\OPT}{\mathrm{OPT}}
\newcommand{\UDG}{\mathrm{UDG}}
\newcommand{\R}{\mathbb{R}}

\newcommand{\probspan}{\textsc{Minimum $t$-Spanner}\xspace}
\usetikzlibrary{calc,decorations.pathreplacing}

\usepackage{needspace}
\usepackage{ 
boxedminipage,
etoolbox,
framed,
ifthen,
tabularx,
tcolorbox,
tikz,
xifthen
}

\newlength{\RoundedBoxWidth}
\newsavebox{\GrayRoundedBox}
\newenvironment{GrayBox}[1]%
   {\setlength{\RoundedBoxWidth}{.93\textwidth}
    \def\boxheading{#1}
    \begin{lrbox}{\GrayRoundedBox}
       \begin{minipage}{\RoundedBoxWidth}}%
   {   \end{minipage}
    \end{lrbox}
    \begin{center}
    \begin{tikzpicture}%
       \node(Text)[draw=black!20,fill=white,rounded corners,%
             inner sep=2ex,text width=\RoundedBoxWidth]%
             {\usebox{\GrayRoundedBox}};
        \coordinate(x) at (current bounding box.north west);
        \node [draw=white,rectangle,inner sep=3pt,anchor=north west,fill=white] 
        at ($(x)+(6pt,.75em)$) {\boxheading};
    \end{tikzpicture}
    \end{center}}
\newenvironment{defproblemx}[2][]{\noindent\ignorespaces%
                                \FrameSep=6pt%
                                \parindent=0pt%
                \vspace*{-1.5em}
                \ifthenelse{\isempty{#1}}{%
                  \begin{GrayBox}{\textsc{#2}}%
                }{%
                  \begin{GrayBox}{\textsc{#2}  parameterized by~{#1}}%
                }
                \begin{tabular*}{\textwidth}{@{\hspace{.1em}} >{\itshape} p{1.8cm} p{0.8\textwidth} @{}}%
            }{
                \end{tabular*}%
                \end{GrayBox}%
                \ignorespacesafterend
            }  
\newcommand{\defbox}[3]{
\begin{tcolorbox}[ enhanced, attach boxed title to top left={xshift=.25cm, yshift*=-4mm},  colback=white, colframe=black, colbacktitle=white, boxrule=0.6pt,
  title={\color{black}{#1}}, fonttitle=\large, boxed title style={frame hidden, colframe=black, colback=magenta!40}]
    \vspace{-.3em}
    \textbf{Input:}  {#2}

    \medskip
	\textbf{Question:} {#3}
\end{tcolorbox}
}

\renewcommand{\emph}[1]{\textcolor{magenta}{\em #1}}

\renewcommand{\epsilon}{\varepsilon}

\DeclareMathOperator{\poly}{poly}
\DeclareMathOperator{\polylog}{polylog}

\newcommand{\figWindows}[2]{%
\begin{figure}[ht]
    \centering
    \includegraphics[scale=0.65]{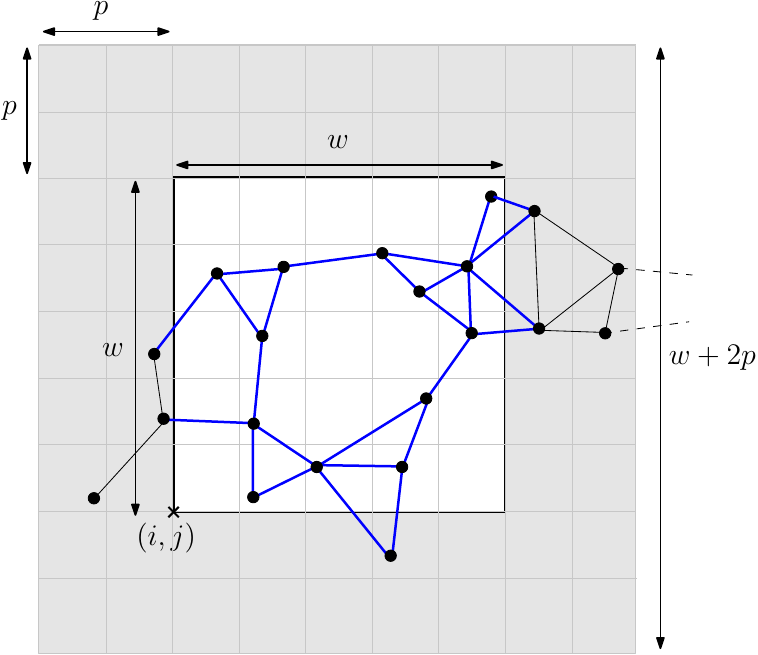}
    \caption{#1}
    \label{#2}
\end{figure}}
\newcommand{\figRepGraph}[2]{%
\begin{figure}[ht]
    \centering
    \includegraphics[scale=0.68, keepaspectratio]{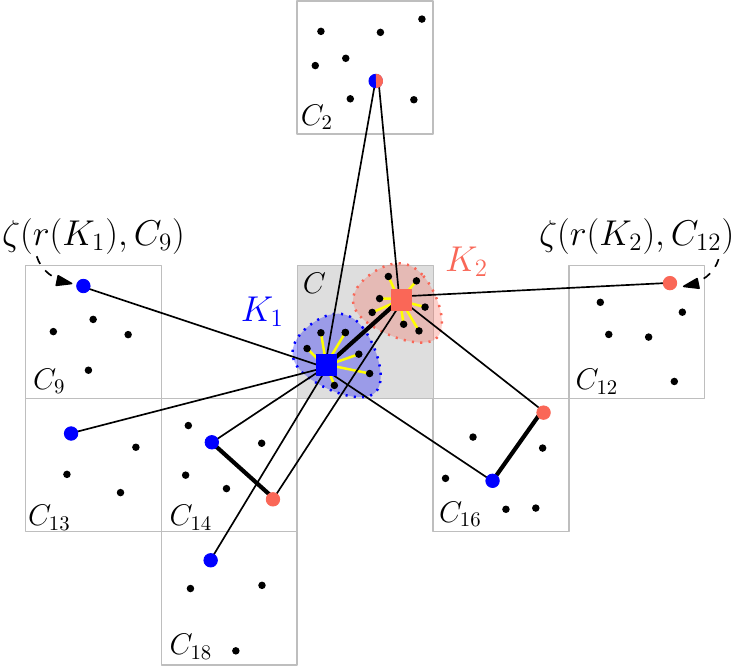}
    \caption{#1}
    \label{#2}
\end{figure}}
\newcommand{\figWalk}[2]{%
\begin{figure}[ht]
    \centering
    \includegraphics[width=.7\textwidth]{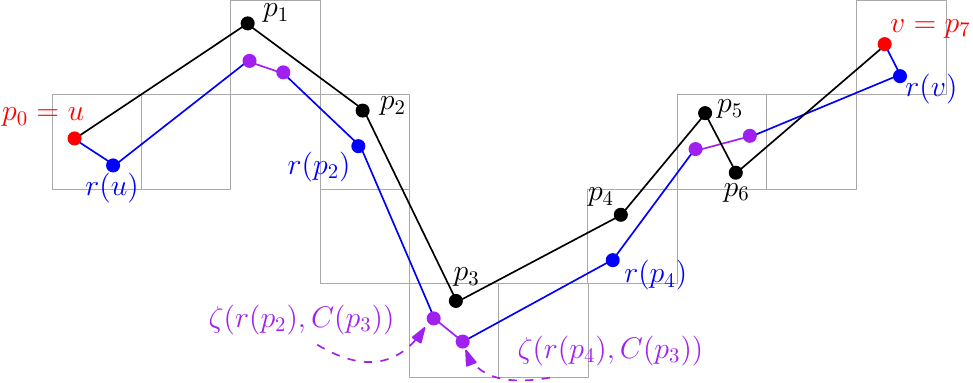}
    \caption{#1}
    \label{#2}
\end{figure}}

\addto\extrasenglish{} 
\addto\extrasenglish{} 

\title{Approximating Minimum Spanners in Unit Disk Graphs and Beyond}
\author{Krishnan Dehaleesan$^{\twemoji{owl}}$}
\author{Laure Morelle$^{\twemoji{owl}}$\footnote{Supported by the Research Council of Norway under the Extreme-Algorithms (grant
no 355137) project.}}
\author{Kirill Simonov$^{\twemoji{owl}}$}
\author{Farehe Soheil$^{{\twemoji{otter}}}$\footnote{Supported by the HPI Research School on Foundations of AI (FAI).\\
Emails: \texttt{krishnan.dehaleesan@uib.no}, \texttt{laure.morelle@uib.no}, \texttt{kirill.simonov@uib.no}, \texttt{farehe.soheil@hpi.de}, \texttt{tomas.turek@uib.no}.
}}
\author{Tomáš Turek$^{\twemoji{owl}}$}

\affil{\twemoji{owl} Department of Informatics, University of Bergen, Norway}
\affil{\twemoji{otter} Hasso Plattner Institute (HPI), University of Potsdam, Germany}

\begin{document}
\maketitle
\begin{abstract}
    Consider the \textsc{Minimum $t$-Spanner} problem: Given a graph $G$, what is its smallest subgraph $H$ such that every pairwise distance in $G$ is stretched by at most a factor of $t$ in $H$? We obtain an EPTAS for \textsc{Minimum $t$-Spanner} on unit disk graphs, with running time $2^{\poly(t, \epsilon^{-1})} \cdot \poly(n)$, for every $t \geq 4$. We further generalize this result to unit ball graphs and to intersection graphs of similarly-sized fat objects in $\mathbb{R}^d$ for any fixed dimension $d$, and provide an extension of the result to $(2, 2)$- and $(3, 1)$-spanners.
    
    A key step in our algorithm is an ``almost optimal'' construction of a $4$-spanner for dense unit disk graphs and the respective generalizations, which may be of independent interest. More concretely, we show that every $n$-vertex unit disk graph contained in a bounding box of area $h$ admits a $4$-spanner with at most $n + O(h)$ edges. Hence, our construction gives an additive offset that only depends on the area of the graph, while $n - 1$ edges are necessary even to preserve connectivity.
    
\end{abstract}

\newpage
\tableofcontents
\newpage

\section{Introduction}
Graph spanners aim to represent the distance structure of the graph in a sparse subgraph. Formally, $H$ is a \emph{$t$-spanner} of $G$, if $H$ is a spanning subgraph of $G$, and for every pair of vertices $u, v \in V(G)$ it holds that $\dist_H(u, v) \leq t \cdot \dist_G(u, v)$; for the purpose of this work, we focus on unweighted graphs. The concept was introduced by Peleg and Sch\"{a}ffer in 1989~\cite{peleg1989}, and has since been extensively studied, with applications in distributed computing~\cite{PelegU89a,AwerbuchBCP98,Elkin05}, network design~\cite{PaulChew89,ChechikLPR09}, and motion planning~\cite{MarbleB13,DobsonB14}, among others.

Let \probspan be the computational problem of finding a $t$-spanner with the fewest number of edges for a given graph $G$.
In their initial work, Peleg and Sch\"{a}ffer established that this problem is NP-hard even when $t = 2$~\cite{peleg1989}.  The NP-hardness of \probspan has been later extended to restricted classes of graphs: bipartite graphs~\cite{cai_np-completeness_1994}, graphs of bounded degree~\cite{CaiK94}, planar graphs~\cite{brandes1998planar}, planar graphs of bounded degree~\cite{kobayashi2018minimum}, and chordal graphs~\cite{venkatesan1997restrictions}. Moreover, the \probspan problem was shown to admit strong inapproximability on {\em general} inputs: Unless NP~$\subseteq$~BPTIME$(2^{\polylog(n)})$, for any $t \geq 3$ and $\epsilon > 0$, \probspan cannot be approximated with ratio better than $2^{(\log^{1 - \epsilon} n)/t}$ in polynomial time~\cite{dinitz2016label}. The best-known algorithmic results are even more pessimistic than the bound above; for example, only $\tilde{O}(n^{1/3})$-factor approximation is known for $t = 3$ and $t = 4$~\cite{DinitzZ16}.

This motivates the search for more favorable approximation results on particular graph classes. 
Given the typical applications for computing sparse spanners in tasks such as network design and motion planning, it is natural to consider geometric graph families. One important example is the case of planar graphs. While \probspan remains NP-hard even on planar graphs with constant degree and value of $t$~\cite{kobayashi2018minimum}, Dragan, Fomin, and Golovach~\cite{dragan2011approx} give an efficient polynomial-time approximation scheme (EPTAS) on planar graphs for every fixed~$t$. Their result also extends to the case of apex-minor-free graphs, and in particular bounded-genus graphs. 

The work of Dragan, Fomin, and Golovach thus resolves the approximation status of \probspan on most important {\em sparse} geometric graph classes. However, the analogous question in the case of {\em dense} geometric graphs remains widely open.
For an initial example, it is known that \probspan is polynomial-time solvable on the class of interval graphs~\cite{MadanlalVR96}; arguably, the linear structure of interval graphs makes this result special. 
A natural generalization of interval graphs are intersection graphs of objects in the plane.
In this work, we focus on unit disk graphs (UDG) as the typical family of dense geometric graphs.

In fact, spanners of unit disk graphs have been studied extensively  in the {\em existential} setting, typically called {\em hop-spanners} in the unweighted case.
As a recent example, Dumitrescu, Ghosh, and T\'{o}th showed that every unit disk graph admits a $3$-spanner with at most $11n$ edges~\cite{dumitrescu2022sparse}.
However, such results only give a constant-factor approximation for \probspan, since the optimal spanner for the given instance may contain as few as $n - 1$ edges. On the other hand, it can be shown that \probspan on unit disk graphs remains NP-hard even for $t=2$ (see \autoref{thm:hard}).

Hence, the main question we ask is the following: {\em Does \probspan admit an EPTAS on unit disk graphs?} A positive answer closes the gap between the constant-factor approximations following from existential results and the NP-hardness of the problem in the exact case, and gives the first analogue of the result of Dragan, Fomin, and Golovach~\cite{dragan2011approx} in the setting of dense geometric graphs.
Before we proceed to our results, it is worth noting that EPTASes for many hard problems are known on unit disk graphs~\cite{Marx05,fomin2012bidimensionality,kisfaludibak2026schemes,LokshtanovP00Z23,BonamyBBCGKRST21}, however the known frameworks do not seem to resolve the \probspan problem; we return to this discussion in the ``Related work''.
\subparagraph{Our contribution.}
Our core result answers the question above affirmatively.
Below, we denote by $\mathrm{OPT}_t(G)$ the minimum number of edges in a $t$-spanner of the graph $G$. 
\begin{restatable}{theorem}{mainthm}
\label{thm:main}
    There is an algorithm that, given a multiset $V \subset \mathbb{R}^2$
    of $n$ points, an integer $t \geq 4$, and a real number $\epsilon > 0$, computes
    a $t$-spanner $H$ of $G = \mathrm{UDG}(V)$ with
    $|E(H)| \leq (1+\epsilon) \cdot \mathrm{OPT}_t(G)$ in time
    $2^{\O(t^4/\epsilon^6)} \cdot n^{\O(1)}$.
\end{restatable}

Here, $\mathrm{UDG}(V)$ is the intersection graph of unit disks with centers in $V$. The algorithm of~\autoref{thm:main} follows the shifting paradigm, introduced by Baker~\cite{baker1994approximation} for planar graphs and by Hochbaum and Maass~\cite{hochbaum1985shifting} for geometric problems, which Dragan, Fomin, and Golovach~\cite{dragan2011approx} also applied to approximate minimum $t$-spanners of planar and apex-minor-free graphs.
In this paradigm, the input is split into overlapping local pieces, a local instance of the problem is solved optimally on each piece, and the union of the local solutions is taken.
Since an edge of an optimal solution may be counted in several overlapping pieces, the algorithm repeats this for all shifts of the pieces and returns the smallest union. Averaging over the shifts shows that this union is close to the optimum.

In unit disk graphs, however, the step of solving the local problems optimally breaks down.
Even a small region of a unit disk graph may contain arbitrarily many vertices that form a clique, so its local problem can be solved neither by exploiting bounded treewidth, as in planar graphs, nor by an exhaustive search whose running time depends only on the size of the region. 

To overcome this issue, we distinguish between regions with few vertices and regions with many vertices, and handle them differently.
Sparse regions are still solved optimally by exhaustive search.
In dense regions, we give up local optimality and use the following existential statement about spanners in unit disk graphs, which may be of independent interest. Intuitively, we show that any $n$-vertex unit disk graph contained in a bounding box of area $h$ admits a 4-spanner with only $n + \O(h)$ edges. Since even preserving the connectivity requires $n - 1$ edges, our construction is very close to this lower bound in the dense case, i.e., when the area $h$ is small. 
The exact statement of our existential result follows next, where $\Gamma$ is an axis-parallel grid with side length $\sqrt{2}$ overlaid on the plane.
Instead of the area $h$, the theorem uses the number $c$ of cells of $\Gamma$ that contain a vertex of $G$.
A bounding box of area $h$ meets only $\O(h)$ cells, so $c$ is at most $\O(h)$.


\begin{restatable}{theorem}{densethm}
\label{thm:dense-spanner}
    Let $G$ be an $n$-vertex UDG whose vertices lie in $c$ cells of $\Gamma$.
    Then $G$ has a subgraph $H$ with $|E(H)| = n + \O(c)$ such that
    $\dist_H(u,v) \leq \left\lceil \tfrac{3}{2}\dist_G(u,v) \right\rceil + 2$ for all distinct $u,v \in V(G)$, and $H$ can be computed in polynomial time.
    In particular, $H$ is an $(\alpha,\beta)$-spanner of $G$ for all integers $\alpha \geq 2$ and $\beta \geq 0$ with $\alpha + \beta \geq 4$.
\end{restatable}

Note that the theorem is stated for the more general case of {\em mixed stretch}, where $H$ is an \emph{$(\alpha, \beta)$-spanner} of $G$ if $\dist_H(u,v) \leq \alpha \cdot \dist_{G}(u,v) + \beta$ for all $u, v \in V(G)$. In particular, $t$-spanners are the same as $(t, 0)$-spanners, hence \autoref{thm:dense-spanner} also provides a $4$-spanner of the described size.

\autoref{thm:dense-spanner} can be seen as a ``parameterized'' spanner construction. Recall that most existential results bound the size of the spanner in terms of the number of vertices $n$ only, e.g., the $11n$ edge bound for $3$-spanners in unit disk graphs~\cite{dumitrescu2022sparse}. 
Such a bound cannot come close to the trivial lower bound of $n-1$ edges, since some unit disk graphs need a constant factor more edges in every spanner~\cite{dumitrescu2022sparse}.
In contrast, by introducing the area parameter $c$, the construction of \autoref{thm:dense-spanner} can be arbitrarily close to the ``necessary'' budget of $n - 1$, provided that $c$ is small, that is, when the graph is dense. In fact, the construction of~\cite{dumitrescu2022sparse} can also be adapted to this form, however the stretch guarantee would only be $3 \cdot \dist_G(u,v) + 2$; our result additionally improves the stretch to $\left\lceil \tfrac{3}{2}\dist_G(u,v)\right\rceil + 2$. This improvement also becomes important for the generalizations of our EPTAS, as discussed next.

\iffull Next\fi, we generalize the result of \autoref{thm:main} in several directions. First, observe that \autoref{thm:main}  does not cover the case of $t=2$ or $t=3$ and this is a natural limitation of the existential construction given by \autoref{thm:dense-spanner}.
While we leave an analogue of \autoref{thm:main} for stretch $2$ and $3$ open, we extend the result to the case of mixed stretch. In the following, the \textsc{Minimum $(\alpha, \beta)$-Spanner} problem is defined analogously with respect to $(\alpha,\beta)$-spanners. As our first extension, we show that \textsc{Minimum $(\alpha, \beta)$-Spanner} admits an EPTAS on unit disk graphs for all $\alpha \geq 2$ and $\beta \geq 0$ with $\alpha + \beta \geq 4$. In particular, this covers also (2, 2)- and (3, 1)-spanners, partially resolving the case of multiplicative stretch $2$ and $3$.



Second, we consider the extension of \autoref{thm:main} to unit ball graphs in $\mathbb{R}^d$, as opposed to unit disk graphs in the plane. We show that effectively the same result holds for every fixed value of the dimension $d \geq 2$. Finally, we observe that our argument is not specific to the shape of the unit disk or ball. In fact, our result extends also to {\em intersection graphs of similarly-sized fat objects}, which is a common generalization of unit disk graphs considered in the literature~\cite{deBergBKMZ20,kisfaludibak2026schemes}. Given $0 < r \leq R$, we say that $\mathcal{F}$ is a collection of \emph{$(r,R)$-fat objects} in $\mathbb{R}^d$, if every $F \in \mathcal{F}$ contains a ball of radius $r$, and is contained in a ball of radius $R$ (with the same center). 
Combining the extensions above together, we obtain the most general version of our result, stated next.

\begin{restatable}{theorem}{allextthm}
\label{thm:main-ext}
For every $\alpha \geq 2$ and $\beta \geq 0$ with $\alpha + \beta \geq 4$, every $d \geq 2$, every $0 < r \leq R$, and every $\epsilon>0$,
    \textsc{Minimum $(\alpha, \beta)$-Spanner} on intersection graphs of $(r,R)$-fat objects in $\mathbb{R}^d$ admits an EPTAS running in time 
    $2^{\poly_{d,r,R}(\alpha, \beta, 1/\epsilon)} \cdot n^{\O(1)}$.
    The coordinates of the centers of the $(r,R)$-fat objects and the intersecting pairs must be given in the input.

\end{restatable}

The generalization to higher dimensions and fat objects is mostly technical, but the generalization to the mixed stretch requires additional steps. 
Observe that a long shortest path may go through many local pieces, and each local solution provides a path with stretch at most $(\alpha,\beta)$.
Concatenating these paths gives a path whose additive error is $\beta$ times the number of pieces, instead of just $\beta$.
To overcome this, we use that the construction of \autoref{thm:dense-spanner} gives paths of stretch roughly $\frac{3}{2}$ instead of $\alpha\ge 2$.
Hence, for a piece with slightly more than $2\beta$ edges, its path is about $\beta$ edges shorter than required.
Consider now a long shortest path that passes through a ``dense'' piece, where the construction of \autoref{thm:dense-spanner} is applied. Given two paths of stretch at most $(\alpha, \beta)$ that replace the prefix and the suffix of the shortest path, their union has an additive term of $2\beta$ in the stretch. Complementing these paths with a path in the middle then compensates the extra $\beta$, keeping the total stretch within the $(\alpha, \beta)$-spanner requirement.
In general, by applying the construction of \autoref{thm:dense-spanner} to thin strips of cells that every long shortest path must cross, we offset the additive errors without adding too many edges.

As with the core algorithm for unit disk graphs, \autoref{thm:main-ext} relies on an analogue of the existential \autoref{thm:dense-spanner}. We state this result in full generality next.

\begin{restatable}{theorem}{densethmext}
\label{thm:dense-spanner-ext}
    Let $d \geq 2$, $0 < r \leq R$ be fixed constants. 
    Let $G$ be an $n$-vertex intersection graph of $(r,R)$-fat objects in $\mathbb{R}^d$ whose inner ball centers lie in $c$ cells of a regular $2r/\sqrt{d}$-grid.
    Then $G$ has a subgraph $H$ with $|E(H)| = n + \O_{d,r,R}(c)$ such that
    $\dist_H(u,v) \leq \left\lceil \tfrac{3}{2}\dist_G(u,v) \right\rceil + 2$ for all distinct $u,v \in V(G)$, and $H$ can be computed in polynomial time.
    In particular, $H$ is an $(\alpha,\beta)$-spanner of $G$ for all integers $\alpha \geq 2$ and $\beta \geq 0$ with $\alpha + \beta \geq 4$.
\end{restatable}

We are not aware of any previous NP-hardness result for \probspan on unit disk graphs. Hence, for completeness, we show that the problem is already NP-hard when $t = 2$.

\begin{restatable}{theorem}{thmhard}
\label{thm:hard}
    \textsc{Minimum $2$-spanner} is NP-complete on unit disk graphs of maximum degree at most
seven, even when a geometric representation is supplied as part of the input.
\end{restatable}

The proof is by a reduction from {\sc Vertex Cover} on UDGs \cite{clark1990unit}: we prove that the minimum spanner of the strong product of the instance $G$ and $K_2$ has $2|E(G)|+\tau(G)$ edges, assuming that $G$ is triangle-free without isolated vertices, where $\tau(G)$ is the vertex cover number of $G$.

\subparagraph*{Related work.}

We refer to the recent survey~\cite{AHMED2020100253} for an extensive overview of the spanner literature.
Typically, works on spanners present existential results, i.e., constructions showing that a spanner with certain stretch and certain sparsity exists for any graph in the given class. This is in contrast to {\em instance-optimal} results, i.e., algorithms which construct optimal or approximately optimal spanner for the {\em given} graph. 

In the unweighted case, where often the terms {\em hop-spanners} or {\em hop-stretch} are used, the bounds on the number of edges in the spanner are usually given in relation to the number of vertices $n$. Here, the most relevant for our work is the sequence of results on hop-spanners for unit disk graphs and their generalizations.
Biniaz~\cite{biniazPlaneHopSpanners2020} presented a $5$-hop spanner
with at most $9n$ edges which is also plane in the given unit disk graph.
Dumitrescu, Ghosh, and T\'oth~\cite{dumitrescu2022sparse} improved the
$5$-hop edge bound to $5.5n$ and gave $3$-hop spanners with at most
$11n$ edges.  Conroy and T\'oth~\cite{conroy2023hop} showed
that every disk graph admits a $3$-hop spanner with $\O(n \log n)$ edges, which also holds for fat convex objects in the plane. Chan and Huang~\cite{ChanH23} extended to more general objects, showing the existence of an $\O(1)$-spanner of extremely close to linear size for intersection graphs of $d$-dimensional fat objects. Bhore, Chan, Huang, Smorodinsky, and T\'{o}th~\cite{BhoreCHST25} further improved the bounds.

Other cases of spanners are naturally weighted, such as Euclidean spanners where the distances are given by the Euclidean distance between the input points. In this case, the total weight of the included edges acts as the sparsity measure of the spanner, and the bounds on the total weight are often in terms of {\em lightness}, i.e., the ratio of the spanner weight to the weight of the minimum spanning tree. The latter acts as a natural lower bound on the weight of the spanner, analogously to $n - 1$ in the unweighted case. A seminal result in the area shows that the greedy spanner with stretch $(1 + \epsilon)$ has lightness $\O(\epsilon^{-d})$ in $\mathbb{R}^d$, which is also tight~\cite{RaoS98,LeS25}. Damian and Pemmaraju~\cite{damian2010localized} construct localized geometric spanners for quasi-unit disk graphs with stretch
$1+\delta$, bounded degree, and constant lightness. Some instance-optimal results are also known in the geometric setting: Gudmundsson and Smid~\cite{gudmundsson2009geometric} show that deciding whether
a Euclidean graph contains a $t$-spanner with at most $m$ edges is NP-hard for
every $t>1$, and a bicriteria approximation of the Euclidean spanner is given in~\cite{LeSTTZ24}. The authors of~\cite{LeSTTZ24} also point out the gap between existential constructions and instance-optimal results, and explicitly ask for instance-optimal spanners in unit disk graphs, which are given by~\autoref{thm:main} in the unweighted case.

In addition to NP-hardness, inapproximability and approximation results for \probspan mentioned earlier, the problem has been explored from the perspective of fixed-parameter tractability. 
Kobayashi~\cite{kobayashi2018minimum} gives an FPT algorithm
for deciding whether at least $k$ edges can be deleted while retaining
a $t$-spanner, where the parameter is $k + t$. A similar result has been shown for additive stretch~\cite{Kobayashi20}, in the directed version~\cite{FominGLMSS22}, and the setting of independent weights and lengths was also considered~\cite{BCJ26}. Notably, these results assume exponential dependence on the number of edges removed to obtain the spanner; our EPTAS instead depends exponentially only on $t$ and~$\epsilon$, while the number of edges in either the spanner or its complement may be arbitrary.

A number of other problems have been previously shown to admit approximation schemes on unit disk graphs. Many of these results~\cite{HuntMRRRS98,ErlebachJS05,Chan03,Marx05} trace back to the classical shifting strategy introduced by Baker~\cite{baker1994approximation} for planar graphs and by Hochbaum and Maass~\cite{hochbaum1985shifting} for disk problems. Marx~\cite{Marx05} observes that existence of an EPTAS on unit disk graphs is not automatic: \textsc{Vertex Cover} admits one, but \textsc{Independent Set} does not, unless FPT $=$ W[1], while both problems admit EPTASes on planar graphs. It is also known that \textsc{Subset TSP} and \textsc{Steiner Tree} admit EPTASes on unit disk graphs, but are APX-hard on unit ball graphs in $\mathbb{R}^3$~\cite{kisfaludibak2026schemes}, while for \textsc{Clique} the same divide arises between $d = 3$ and $d = 4$~\cite{BonamyBBCGKRST21}. Fomin, Lokshtanov, and
Saurabh~\cite{fomin2012bidimensionality} obtain EPTASes for a broad class of
problems, including \textsc{Feedback Vertex Set}, \textsc{Vertex Cover}, and
\textsc{Cycle Packing}, by combining bidimensionality with the removal of large
cliques. Their framework applies to minor-bidimensional problems, which in particular
requires that the optimum does not increase when taking minors.
\textsc{Minimum $t$-Spanner} does not have this property. For instance, for $n\geq t+2$, the cycle $C_n$ is a subgraph of the complete
graph $K_n$, but $\mathrm{OPT}_t(C_n)=n$, whereas $\mathrm{OPT}_t(K_n)=n-1$. The algorithm of~\cite{fomin2012bidimensionality} also needs a way of efficiently removing large cliques, which is not clear in case of \probspan---our algorithm resolves this by the construction in~\autoref{thm:dense-spanner} and the gluing argument in~\autoref{thm:main}. In another work~\cite{LokshtanovP00Z23}, the authors propose a framework for EPTASes on disk graphs; however, it is restricted to vertex deletion problems, which does not cover \probspan.

\section{Preliminaries}\label{sec:prelims}
In this section we define the spanner problems we study, fix the grid that we lay over a unit disk graph, and record two basic tools that we use throughout the paper.


A spanner of a graph $G$ is a subgraph of $G$ on the same vertex set that approximately preserves all distances of $G$. The quality of this approximation can be measured by a multiplicative and an additive stretch, which leads to the following problem.

\defbox
{\sc Minimum $(\alpha, \beta)$-Spanner}%
{A graph $G=(V,E)$, and integers $\alpha \geq 1, \beta \geq 0$.}
{Find a subgraph $H \subseteq G$ with $V(H) = V(G)$, minimizing $|E(H)|$, such that, for every $u,v \in V(G)$,
$$\dist_H(u,v) \leq \alpha \cdot \dist_{G}(u,v) + \beta.$$}

A feasible solution is called an \emph{$(\alpha,\beta)$-spanner} of $G$. We refer to $\alpha$ as the \emph{multiplicative stretch} and to $\beta$ as the \emph{additive stretch}.
We call a $(t,0)$-spanner a \emph{$t$-spanner} and shorten {\sc Minimum $(t,0)$-Spanner} to {\sc Minimum $t$-Spanner}.
We write $\mathrm{OPT}_t(G)$ for the minimum number of edges in a $t$-spanner of $G$ and omit the subscript when $t$ is clear from the context.
Since $G$ itself is a $t$-spanner of $G$, a solution always exists, and the difficulty lies in minimizing the number of edges.
Our algorithm splits the graph into small local pieces, solves the problem on each piece, and combines the solutions.
Within a piece, only the distances between a prescribed set of vertex pairs need to be preserved, which leads to the following partial version of the problem.
\defbox
{\sc Partial $(\alpha, \beta)$-Spanner}%
{A graph $G=(V,E)$, a set of vertex pairs $S \subseteq V(G) \times V(G)$, and integers $\alpha \geq 1, \beta \geq 0$.}
{Find a subgraph $H \subseteq G$ with $V(H) = V(G)$, minimizing $|E(H)|$, such that, for every $(u, v) \in S$,
$$\dist_H(u,v) \leq \alpha \cdot \dist_{G}(u,v) + \beta.$$}
As before, we shorten {\sc Partial $(t,0)$-Spanner} to {\sc Partial $t$-Spanner}.

\subparagraph{Unit disk graphs.}
Let $V \subset \mathbb{R}^2$ be a finite multiset of points in the Euclidean plane.
The \emph{unit disk graph} of $V$, denoted by $\mathrm{UDG}(V)$, is the intersection graph of the disks of radius~$1$ centred at the points of $V$.
In other words, $\mathrm{UDG}(V)$ has vertex set $V$, and $\{u,v\}$ is an edge if and only if the Euclidean distance between $u$ and $v$ is at most $2$, that is, $\|u-v\|_2 \le 2$.
We use the terms centre and vertex interchangeably.
A \emph{bounding box} of $\mathrm{UDG}(V)$ is an axis-parallel rectangle that contains $V$ and whose side lengths are at least $2$.
The lower bound on the side lengths excludes degenerate rectangles, such as a segment of area $0$ containing a path, and can always be achieved by enlarging the rectangle.

Throughout the paper, $G$ is an unweighted unit disk graph given together with its representation $V \subset \mathbb{R}^2$, and $n \coloneqq |V|$.
We assume without loss of generality that $G$ is connected, as otherwise we solve the problem on each connected component separately.

\subparagraph{The grid.}

Let $\Gamma$ be the axis-parallel grid partitioning the plane into square cells of side length $\sqrt{2}$. 
For $i,j\in\mathbb Z$, let
$$
C_{i,j}
\coloneqq
[\sqrt{2}\,i,\sqrt{2}(i+1)]
\times
[\sqrt{2}\,j,\sqrt{2}(j+1)]
$$
denote the cell in column $i$ and row $j$.

Since translating $V$ preserves Euclidean distances, we may assume that no vertex lies on a cell boundary, and that the leftmost column and the bottommost row containing vertices both have index $1$.

\begin{figure}[ht]
    \centering
    \includegraphics[scale=0.92]{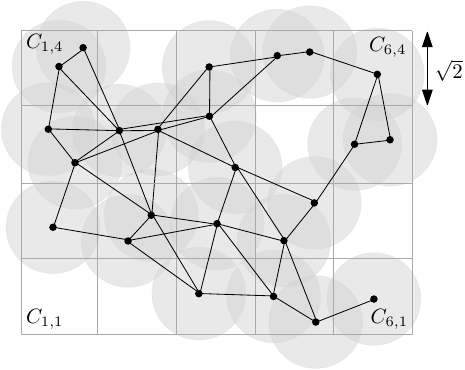}
    \caption{A unit disk graph with the grid $\Gamma$ of cells of side length $\sqrt{2}$ laid over it.}
    \label{fig:udg-grid}
\end{figure}

Let $\ell$ and $k$ be the largest column and row indices, respectively, of cells containing vertices.
We denote the set of all cells from the resulting finite $\ell\times k$ subgrid by
$$
\mathcal{C} \coloneqq
\{C_{i,j} \mid i\in[\ell],\ j\in[k]\}.
$$
Since $G$ is connected and every edge has Euclidean length at most $2$, we have $\ell,k = \O(n)$.
For $v \in V(G)$, let $C(v)$ be the cell that contains $v$, and for a cell $C$, let $V(C)$ be the set of vertices in $C$.
We call $C$ \emph{occupied} if $V(C) \neq \emptyset$.
We measure the distance between cells by the $L_\infty$ (Chebyshev) distance of their indices, that is, $\dist_\Gamma(C_{i,j}, C_{i',j'}) \coloneqq \max(|i-i'|, |j-j'|)$.
\autoref{fig:udg-grid} illustrates a unit disk graph together with this grid.

The side length $\sqrt{2}$ is chosen so that every cell has diameter exactly $2$, the maximum length of an edge.
This choice gives two elementary geometric properties that we use throughout the paper.
\begin{observation}\label{algm:obs:clique}
    For every cell $C \in \mathcal{C}$, the set $V(C)$ induces a clique in $G$.
\end{observation}
\begin{proof}
    The diameter of each cell is $\sqrt{(\sqrt 2)^2 +(\sqrt 2)^2} = 2$, so any two centres in $C$ are at Euclidean distance at most $2$ and hence adjacent.
\end{proof}
\begin{observation}\label{algm:obs:cell-dist}
    For every $\{u,v\} \in E(G)$, it holds that $\dist_\Gamma(C(u), C(v)) \leq 2$. 
\end{observation}
\begin{proof}
    If two cells have $\Gamma$-distance at least $3$, then they are separated horizontally or vertically by a Euclidean distance of at least $2\sqrt{2}>2$. Hence, they cannot contain the two endpoints of an edge of~$G$ at the same time.
\end{proof}

We next record a standard property of multiplicative spanners. To prove that a subgraph $H$ is a $t$-spanner of $G$, it suffices to verify the stretch condition for each edge of $G$.
This criterion allows us to combine solutions of local instances into a spanner of the entire graph.


\begin{proposition}[\cite{peleg1989}]\label{algm:lem:edgewise}
    Let $G$ be a graph, $H \subseteq G$ be a subgraph with $V(H) = V(G)$, and $t \geq 1$.  If
    $\dist_H(u,v) \leq t$ for every edge $\{u,v\} \in E(G)$, then $H$ is a
    $t$-spanner of $G$.
\end{proposition}

Motivated by \autoref{algm:lem:edgewise}, we call a $u$--$v$ path in
$G$ with at most $t$ edges a \emph{certificate} of stretch~$t$ for the edge
$\{u,v\} \in E(G)$. Thus, $H \subseteq G$ is a $t$-spanner of
$G$ if and only if every edge of $G$ has a certificate in $H$.





Finally, we state the running time of solving the partial problem by brute force.

\begin{lemma}\label{algm:lem:brute}
    For any $n$-vertex graph $G$, any set $S \subseteq V(G) \times V(G)$, and any integers $\alpha \geq 1$ and $\beta \geq 0$, the instance $(G,S,\alpha,\beta)$ of \textsc{Partial $(\alpha,\beta)$-Spanner} can be solved optimally in time $2^{n^2} \cdot n^{\O(1)}$.
\end{lemma}

\begin{proof}
    We first compute $\dist_G(u,v)$ for all $(u,v) \in S$ once, by breadth-first search in $G$.
    We then enumerate all $2^{|E(G)|} \leq 2^{\binom{n}{2}}$ spanning subgraphs $H \subseteq G$. For each $H$, we check feasibility in time $n^{\O(1)}$ by running a breadth-first search in $H$ from every vertex that appears in a pair of $S$, and we return a feasible subgraph with the fewest edges.
\end{proof}

With these tools at hand, we now turn to the core of our approach, which is to localize the problem to bounded regions of the grid.
\section{Localization via Windows}
\label{sec:localization-via-windows}
For the problems related to distances and connectivity, the geometry of unit disk graphs allows to look for solutions in a local neighbourhood of the vertices.
More formally, since every edge of a unit disk graph has Euclidean length at most $2$, the vertices lying on a path with at most $t$ edges can only be at Euclidean distance at most $2t$ from the endpoints of the path.

This property is indeed useful for the minimum $t$-spanner problem, since for every edge $\{u,v\}$ of the input graph, a certificate of stretch $t$ is contained in a bounded neighbourhood of $C(u)$ and $C(v)$.
The following lemma formalizes this locality property.


\begin{lemma}\label{algm:lem:locality}
    Let $G$ be a $\UDG$ and $u \in V(G)$. Any vertex $v \in V(G)$, with distance $\dist_G(u,v) \leq t$, lies in a cell at $\Gamma$-distance at most $\lceil \sqrt{2}\,t\rceil$ from $C(u)$.
\end{lemma}
\begin{proof}
    Let $\pi_{uv}$ be a shortest $u$--$v$ path in $G$.
    By definition $\pi_{uv}$ has at most $t$ edges.
    Moreover, since $G$ is a $\UDG$, every edge of $G$ has Euclidean length at most $2$.
    Hence every vertex $x \in \pi_{uv}$ on
    the path satisfies $\lVert x-u\rVert_2 \leq 2t$, so each coordinate of $x$ differs
    from the corresponding coordinate of $u$ by at most $2t$.
    On the other hand, since each grid cell is a square with side length $\sqrt{2}$, the row and
    column indices of $C(x)$ differ from those of $C(u)$ by at most
    $\lceil 2t / \sqrt{2} \rceil = \lceil \sqrt{2}\, t\rceil$, which gives the $\Gamma$-distance of at most
    $\lceil \sqrt{2}\, t \rceil$ from $C(u)$.
\end{proof}

Since every vertex of a certificate is close to one of the endpoints of the
certified edge, we obtain the following bound

\begin{corollary}\label{algm:cor:locality}
    Any vertex of a certificate of an edge $\{u,v\} \in E(G)$ is contained in a cell at $\Gamma$-distance at most $\lceil\frac{\sqrt2}{2}\,t\rceil+2$ from $C(u)$ and $C(v)$.
\end{corollary}
\begin{proof}
    Let $w$ be a vertex of a certificate of an edge $\{u,v\} \in E(G)$.
    Thus, $w$ is a vertex of a $u$--$v$ path $P$ with at most $t$ edges.
    Therefore, there is one of $u$ and $v$, say $u$, such that $\dist_G(u,w)\le t/2$.
    By \autoref{algm:lem:locality}, $C(w)$ is at $\Gamma$-distance at most $\lceil\frac{\sqrt2}{2}\,t\rceil$ from $C(u)$.
    Moreover, by \autoref{algm:obs:cell-dist}, $C(u)$ is at $\Gamma$-distance at most two from $C(v)$.
    Therefore, $C(w)$ is at $\Gamma$-distance at most $\lceil\frac{\sqrt2}{2}\,t\rceil+2$ from $C(v)$.
\end{proof}

By \autoref{algm:cor:locality}, we only need to search for certificates inside bounded regions of the grid,
which we call {\em windows}.

\subsection{Windows}

Throughout the paper, fix an integer stretch $t \geq 4$ and an accuracy
parameter $\epsilon > 0$.
A window is described by two integers, the \emph{padding width} $p$ and the
\emph{core width} $w$, which we set to
\begin{equation}\label{eq:window-params}
    p \coloneqq \left\lceil \frac{\sqrt{2}}{2}\,t \right\rceil + 2
    \qquad\text{and}\qquad
    w \coloneqq \left\lceil \frac{12p}{\epsilon} \right\rceil.
\end{equation}


\subparagraph*{Window.}
Intuitively, a window is a square block of $w\times w$ grid cells, called its
\emph{core}, surrounded by a frame of $p$ further layers of cells, called its
\emph{padding}.
The core determines which edges the window is responsible for, namely the
edges with an endpoint in the core.
The padding provides enough room so that, by \autoref{algm:cor:locality}, short
certificates of these edges do not need to leave the window.
Formally, for $(i,j)\in\mathbb Z^2$, we define the \emph{core} $K(i,j)$ to be the set of cells in a column between $i$ and $i+w-1$ and a row between $j$ and $j+w-1$, that is:
\[
    K(i,j)
    \coloneqq
    \bigl\{
        C_{r,s} :
        r\in\{i,\ldots,i+w-1\},
        \ s\in\{j,\ldots,j+w-1\}
    \bigr\}.
\]
The \emph{window} $W(i,j)$ is obtained by adding $p$ layers of cells around this core, that is
\[
    W(i,j)
    \coloneqq
    \bigl\{
        C_{r,s} :
        r\in\{i-p,\ldots,i+w-1+p\},
        \ s\in\{j-p,\ldots,j+w-1+p\}
    \bigr\}.
\]
The cells in $W(i,j)\setminus K(i,j)$ form the \emph{padding};
see~\autoref{fig:windows}.
Note that every window consists of exactly
\begin{equation}\label{algm:eq:number-window-cells}
    Q \coloneqq (w + 2p)^2
\end{equation}
cells.
Let $W = W(i,j)$ be a window with core $K = K(i,j)$.
We associate the following sets and graphs with $W$; see~\autoref{fig:windows}.
\figWindows{
A window $W=W(i,j)$. The small squares are the cells of the grid, and the window is the whole large square, consisting of $(w+2p)\times(w+2p)$ cells. The gray area is the padding and the white square is the core $K$. The vertices of $V_W$ are the black vertices, and the window graph $G_W$ consists of them and the solid edges between them. The blue edges are the covered edges $A_W$, as they have at least one endpoint in the core, while the black edges are not covered by $W$. Dashed edges are edges of $G$ that leave the window and do not belong to $G_W$.
}{fig:windows}
\smallskip
\begin{itemize}
    \item The \emph{covered edges} $A_W$ of $W$ are the edges of $G$ with at least one endpoint in the core:
    \[
        A_W \coloneqq \{\{u,v\} \in E(G) : C(u) \in K \text{ or } C(v) \in K\}.
    \]    
    \item The \emph{window vertices} $V_W$ of $W$ are the vertices of $G$ whose cells lie in the window:
    \[
        V_W \coloneqq \{v \in V(G) : C(v) \in W \}.
    \]
    \item The \emph{required vertices} $U_W$ of $W$ are the endpoints of the covered edges:
    \[
        U_W \coloneqq \{u \in V_W : \{u,v\} \in A_W \text{ for some } v \in V_W \}.
    \]
    \item The \emph{window graph} of $W$ is the subgraph of $G$ induced by the window vertices, $G_W \coloneqq G[V_W]$.
\end{itemize}

By definition, for every window $W$, each of its covered edges lies completely in the window, that is $A_W \subseteq E(G_W)$.
This is because at least one of the endpoints of a covered edge lies in the core, and by \autoref{algm:obs:cell-dist} the other lies in a cell at $\Gamma$-distance at most $2 \leq p$ from it, hence still inside $W$.
Note that a required vertex may lie in the padding, namely when it is
adjacent to a vertex in the core.

\subparagraph*{Window instance.}
For a window $W$, the tuple $(G_W, A_W, t)$ denotes a \textsc{Partial $t$-Spanner} instance, also referred to as \emph{window instance}.
We call a subgraph $H \subseteq G_W$ with $\dist_H(u,v) \leq t$ for every $\{u,v\} \in A_W$ a \emph{partial $t$-spanner of $W$}.
The window instance asks for a partial $t$-spanner of $W$ with as few edges as possible.
Note that not every partial $t$-spanner of $W$ is optimal; for example, $G_W$ itself is one.



Intuitively, for each edge of $G$ that has at least one endpoint in the core $K(i,j)$, we want to find a certificate of length at most $t$. 
Due to~\autoref{algm:cor:locality}, the edges of such certificates may pass through any vertices of the window, including vertices in padding cells, but they may not leave the window. 

We write $\mathrm{OPT}(W)$ for the minimum number of edges of a partial
$t$-spanner of $W$.
Each window instance is optimized independently.  Its certifying paths may
use any vertices and edges of $G_W$, including padding vertices and edges
outside $A_W$.


\subsection{Shifted Window Families}
\label{sec:shifted-window-families}
A single window covers only the edges incident to its core.
To obtain a spanner of $G$, we therefore organize windows into families
whose cores partition the grid, ensuring that every edge is covered by some
window.
We solve the window instances of a family independently and call them \emph{window solutions}.
Averaging over the translations will later allow us to choose one whose
window solutions have small total cost.  This is the shifting idea underlying the algorithm. 


For a tuple $(a,b) \in \{0,1, \dots, w-1\}^2$, which we refer to as a \emph{shift}, the cores $K(a+iw,b+jw)$ with $i,j\in\mathbb Z$ partition the cells of $\Gamma$.
A window whose core contains no vertex of $G$ covers no edge, so it needs no solution and we discard it.
Hence, we define the family of windows
\[
    \mathcal{W}(a,b)
    \coloneqq
    \bigl\{\,W(a+iw,b+jw):i,j\in\mathbb Z, \text{ and } K(a+iw,b+jw) \cap V(G) \neq \emptyset\,\bigr\}.
\]

There are $w^2$ distinct shifts because translating the tiling by $w$ cells
in either direction produces the same family.
Since the cores of the windows in $\mathcal{W}(a,b)$ are pairwise disjoint and each of them contains a vertex of $G$, every family consists of at most $n$ windows.
Moreover, $\mathcal{W}(a,b)$ can be computed in polynomial time by determining, for every vertex $v$, the core containing $C(v)$.

By definition, the cores in {\em each} family are pairwise disjoint, whereas the padded windows
may overlap.  The following lemma shows that this overlap is bounded.

\begin{lemma}\label{algm:obs:overlap}
    For every shift $(a,b) \in \{0,1, \dots, w-1\}^2$, every occupied cell of $\mathcal{C}$ belongs to exactly one window core
    and to at most four windows of the family $\mathcal{W}(a,b)$.
\end{lemma}


\begin{proof}
    Fix a shift $(a,b)$. 
    The cores $K(a+iw,b+jw)$ for $i,j\in\mathbb{Z}$ partition the cells of the grid.
    Therefore, a cell $C$ belongs to exactly one window core $K(a+iw,b+jw)$, and if $C$ is occupied, then the window $W(a+iw,b+jw)$ belongs to $\mathcal{W}(a,b)$.
    Given that $2p\le w$, the cell $C$ is additionally at most contained in the padding of the windows $W(a+iw+\tau,b+jw)$, $W(a+iw,b+jw+\nu)$, and $W(a+iw+\tau,b+jw+\nu)$ for some $\tau,\nu\in\{-w,w\}$.
    Hence the result.
%
\end{proof}




\begin{lemma}\label{algm:lem:feasible}
    Let $G$ be a $\UDG$, $(a,b) \in \{0,\dots,w-1\}^2$ be a shift, $t \geq 1$, and for every
    window $W \in \mathcal{W}(a,b)$, let $H_W$ be a partial $t$-spanner of $W$.
    Then
    \[
        H \coloneqq \Bigl(V(G),\ \bigcup_{W\in\mathcal W(a,b)} E(H_W)\Bigr)
    \]
    is a $t$-spanner of $G$.
\end{lemma}

\begin{proof}
    Each $H_W$ is a subgraph of $G_W$ and hence a subgraph of $G$.  By
    \autoref{algm:lem:edgewise}, it suffices to certify every edge of $G$.
    Let $\{u,v\}\in E(G)$.  Since $C(u)$ is occupied, by \autoref{algm:obs:overlap}, the core of some window
    $W'\in\mathcal{W}(a,b)$ contains $C(u)$ and hence $\{u,v\} \in A_{W'}$.  Since $H_{W'}$ is a partial $t$-spanner of $W'$, we have
    $\dist_{H_{W'}}(u,v)\leq t$, and therefore
    $\dist_H(u,v)\leq t$ as well.
\end{proof}


\section{Solving a Window Instance}
\label{sec:solving-window}
In a shifted family of windows, by~\autoref{algm:lem:feasible}, partial $t$-spanners of the windows can be combined into a $t$-spanner of the entire graph.


So the next step is to solve for each window $W$ its window instance $(G_W, A_W, t)$, and we do it in two different ways depending on the number of vertices in the window.
Windows containing only a bounded number of vertices are solved optimally by exhaustive search, as stated in \autoref{algm:lem:brute}. For windows with more vertices, we now
introduce a general construction that produces a sufficiently small spanner, with the desired stretch.


This construction relies on two geometric properties.  First,
all vertices in the same cell are pairwise adjacent
(\autoref{algm:obs:clique}).  Second, the neighbours of vertices in a fixed cell
lie in a bounded number of nearby cells
(\autoref{algm:lem:cell-neighbours}).  Thus, each cell has only a bounded number
of vertex types, distinguished by which cells contain their neighbours.
We keep one representative per type.  The clique property then allows us to add an edge between each
remaining vertex an its representative.  Together,
these properties allow paths of any length to be rerouted through a bounded
number of representatives per cell, with a controlled increase in the path length.


\paragraph*{The Representative Graph}
\label{sec:representative-graph}

For every vertex $v \in V(G)$, the \emph{cell neighbourhood} of $v$ is defined as the set of all cells where $v$ has a neighbour:
\[
    \cellneigh(v) \coloneqq \bigl\{\, C \in \mathcal{C} : C \neq C(v), \,
    \exists\, u \in V(C) \text{ with } \{u,v\} \in E(G) \,\bigr\}.
\]
We say that two vertices $u, v$ are \emph{equivalent}, written as $u \sim v$, if they belong to the same cell and have the same cell neighbourhood, i.e. $C(u) = C(v)$ and $\cellneigh(u) = \cellneigh(v)$. 
Note that $\sim$ is an equivalence relation on $V(G)$. 

Exploiting the geometric properties of the graph, the following lemma bounds the size of the cell neighbourhood for each vertex.

\begin{lemma}\label{algm:lem:cell-neighbours}
For every cell $C \in \mathcal{C}$, at most $20$ cells other than $C$ contain a neighbour of a vertex in $C$.
Moreover, the cell neighbourhood of every vertex in $C$ is contained in one of at most $8$ fixed sets of at most $13$ cells each.
\end{lemma}
\begin{proof}
    Recall that $G$ is a unit disk graph, and every neighbour of a vertex $v$ lies at Euclidean distance at most $2$ from $v$.
    Fix a cell $C$.
    By~\autoref{algm:obs:cell-dist}, every cell in $\cellneigh(v)$ for $v \in C$ has $\Gamma$-distance at most $2$ from $C$.
    Hence, all cells that may contain a neighbour of a vertex in $C$ lie in the $5 \times 5$ block of cells centred at $C$.
    The four corner cells of this block cannot contain neighbours of vertices in $C$, since their Euclidean distance from $C$ is at least $2$, with equality possible only on cell boundaries.
    Since $\Gamma$ is constructed such that no vertex lies on a cell boundary, the Euclidean distance between any vertex of $C$ and any vertex in a corner cell is strictly greater than $2$.
    Thus, there are at most $20$ cells that may contain neighbours of a vertex in $C$; see~\autoref{fig:number-of-classes-a}.

    Number the $20$ cells in the block as $C_1, C_2, \dots, C_{20}$ from top to bottom and from left to right, layer by layer, as illustrated in~\autoref{fig:number-of-classes-a}.
    
    Let $p$ be the central point of $C$ in the underlying Euclidean plane, and partition $C$ into four congruent regions $A_1, A_2, A_3$ and $A_4$ using the horizontal and vertical lines through $p$. Let $A_1$ be the upper-right region.
    In the following argument, we use the closed Euclidean ball $B_2(v) \coloneqq \{x \in \mathbb{R}^2 : \|x-v\|_2 \leq 2\}$ as an auxiliary geometric object which includes all the vertices that can have an edge to $v$.
    By a direct calculation, it is easy to see that, apart from $C$, $B_2(p)$ intersects only the eight cells $\{C_5, C_6, C_7, C_{10}, C_{11}, C_{14}, C_{15}, C_{16}\}$, which share a border or corner with $C$.
    Now consider a vertex $q\in A_1$. The cells $C_4,C_9,C_{13}$ lie in the outermost column to the left of $C$.
    Since $q$ lies in the right half of $C$, its horizontal separation from each of these cells is at least $3\sqrt{2}/2>2$.
    Similarly, the cells $C_{18},C_{19},C_{20}$ lie in the outermost row below $C$, and their vertical separation from $q$ is at least $3\sqrt{2}/2>2$.
    Thus $B_2(q)$ cannot intersect any of these six cells, leaving only $14$ possible cells for neighbours of $q$ outside $C$.

    We can exclude one more cell. The minimum Euclidean distance between a point of $C_1$ and a point of $C_{17}$ is exactly $4$, and this minimum is attained only on cell boundaries.
    Since no vertex lies on a cell boundary, any two vertices $x\in C_1$ and $y\in C_{17}$ satisfy $\|x-y\|_2>4$.
    If both were neighbours of $q$, the triangle inequality would instead give
    \[
        \|x-y\|_2\leq\|x-q\|_2+\|q-y\|_2\leq4,
    \]
    a contradiction. Hence $q$ cannot have neighbours in both $C_1$ and $C_{17}$.
    Its cell neighbourhood is therefore contained in one of the two fixed sets of $13$ cells, which are the $14$ remaining cells with either $C_1$ or $C_{17}$ removed.
    The same argument applies to $A_2,A_3,A_4$ by rotational symmetry.
    Therefore, there are at most $4 \cdot 2 = 8$ sets of cardinality at most
    $13$ that can contain $\cellneigh(v)$ for a vertex $v \in V(C)$.
    We denote the family of these at most $8$ sets by $\mathcal{F}_C$, so that every $F \in \mathcal{F}_C$ consists of at most $13$ cells and, for every $v \in V(C)$, $\cellneigh(v) \subseteq F$ for some $F \in \mathcal{F}_C$.

\begin{figure}[t]
    \centering
    \begin{subfigure}[b]{0.31\textwidth}
        \centering
        \includegraphics[width=\linewidth]{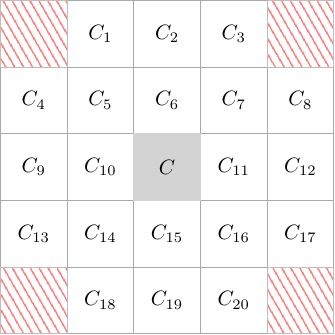}
        \caption{The $20$ candidate cells}
        \label{fig:number-of-classes-a}
    \end{subfigure}
    \hfill
    \begin{subfigure}[b]{0.31\textwidth}
        \centering
        \includegraphics[width=\linewidth]{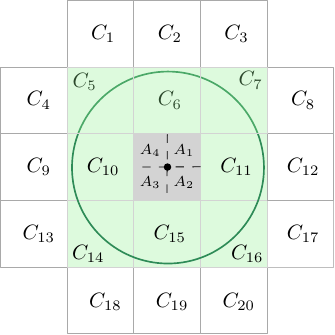}
        \caption{Cells intersected by $B_2(p)$.}
        \label{fig:number-of-classes-b}
    \end{subfigure}
    \hfill
    \begin{subfigure}[b]{0.31\textwidth}
        \centering
        \includegraphics[width=\linewidth]{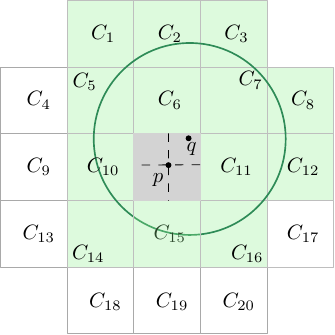}
        \caption{$B_2(q)$ intersects $13$ cells other than $C$.}
        \label{fig:number-of-classes-c}
    \end{subfigure}
    \caption{Cells that can contain neighbours of vertices in a cell $C$. (a) ~All such cells lie in the $5 \times 5$ block of cells centred at $C$.
    The four corner cells (red) are too far away, which leaves $20$ candidate cells $C_1, \dots, C_{20}$. (b)~If $p$ is the centre of $C$ (black dot), then $B_2(p)$ meets exactly $9$ cells. 
    (c)~Moving $p$ inside $C$ to $q$ lets $B_2(q)$ meet up to $13$ cells other than $C$.}
    \label{fig:number-of-classes2}
\end{figure}
 \end{proof}

We now establish an upper bound on the total possible different neighbourhood-equivalence classes for each cell.

\begin{lemma}\label{algm:lem:classes}
    Every cell contains vertices from at most $2^{16}$ neighbourhood-equivalence classes.
\end{lemma}
\begin{proof}
Fix a cell $C$.
Let $\mathcal{F}_C$ be the family of at most $8$ sets from the proof of~\autoref{algm:lem:cell-neighbours}.
For every $v \in C$, its cell neighbourhood $\cellneigh(v)$ is contained in some $F \in \mathcal{F}_C$.
Since the equivalence class of $v$ is determined by $\cellneigh(v)$, every subset of a set $F$ can be a potential equivalence class.
Thus, the total number of equivalence classes in $V(C)$ is at most $|\mathcal{F}_C| \cdot 2^{|F|} \leq 8 \cdot 2^{13} = 2^{16}.$
\end{proof}

We can now explicitly construct the representative graph and its ``star'' augmentation.
\subparagraph*{Representatives and chosen neighbours.}
We pick an arbitrary vertex from every equivalence class $K$ of $\sim$ that we call the \emph{representative} of $K$ and denote by $r(K)$.
For a vertex $v$, we write $r(v)$ for the representative of its class, that is if $v \in K$, then $r(v) \coloneqq r(K)$.
Since $\sim$ only relates vertices in the same cell, $r(v)$ lies in the same cell as $v$, and $r(v) \sim v$.
Moreover, equivalent vertices have the same representative, that is, $u \sim v$ implies $r(u) = r(v)$.

Next, every representative $z$ picks an arbitrary neighbour in each cell of its cell neighbourhood $\cellneigh(z)$.
We call the neighbour picked in a cell $C' \in \cellneigh(z)$ the \emph{chosen neighbour} of $z$ in $C'$, and denote it by $\zeta(z, C')$.

The \emph{representative graph} $R(G)$ is the subgraph of $G$ defined as follows.
Its vertices are all the representatives together with all of their chosen neighbours.
Two vertices of $R(G)$ are adjacent in two cases.
If they lie in the same cell, or if one is a representative and the other is one of its chosen neighbours.
Let $\mathrm{Rep}(G) \coloneqq \{r(v) : v \in V(G) \}$ denote the set of all representatives. Thus,
\begin{equation*}
    \begin{split}
    V(R(G)) &\coloneqq \mathrm{Rep}(G) \;\cup\;
        \{ \zeta(z, C) : z \in \mathrm{Rep}(G),\ C \in \cellneigh(z) \} \text{ and}\\
    E(R(G)) &\coloneqq \Bigl\{\{u,v\} \in \tbinom{V(R(G))}{2} : C(u) = C(v) \Bigr\}
        \;\cup\; \{ \{z,\zeta(z,C)\} : z \in \mathrm{Rep}(G),\ C \in \cellneigh(z) \}.
    \end{split}
\end{equation*}
\autoref{fig:representative-graph} illustrates the construction of $R(G)$ around a cell $C$ with two equivalence classes.

\figRepGraph{
The construction of $R_U(G)$ around a cell $C$ (gray). Each square is a cell of the grid, and only $C$ and the cells containing a chosen neighbour of a representative in $C$ are drawn. The vertices of $C$ form two equivalence classes, $K_1$ (blue region) and $K_2$ (pink region). Their representatives $r(K_1)$ and $r(K_2)$ are the filled squares in the colour of their class, and the other vertices of the classes (black disks inside the coloured regions) are vertices of $U$. In the other cells, the chosen neighbours of the two representatives are drawn in the matching colour, and a vertex chosen by both representatives is half blue and half pink. The black edges join each representative to its chosen neighbours, the thick black edges join vertices of $R(G)$ in the same cell, both in $C$ and in the other cells, and the yellow edges are star edges. For simplicity, only the part of the construction that involves the representatives in $C$ is drawn.
}{fig:representative-graph}
Recall that $\mathcal{C}$ is the finite set of cells in the relevant
$\ell\times k$ grid $\Gamma$ containing all vertices of $G$.
The following lemma states that the number of vertices and edges in a representative graph is bounded by a constant per cell,
and it is stated in terms of the constants
\begin{center}
    $\eta \coloneqq 21 \cdot 2^{16}
    \qquad\text{and}\qquad
    \gamma \coloneqq \eta^2 + 13 \cdot 2^{16}.$
\end{center}

\begin{lemma}\label{lemma:representative-bounds}
    Let $G$ be a $\UDG$ whose vertices lie in $c$ cells.
    Then $|V(R(G))| \leq c \cdot \eta$ and $|E(R(G))| \leq c \cdot \gamma$.
\end{lemma}
\begin{proof}
    Fix a cell $C \in \mathcal{C}$. We first show that $R(G)$ has at most $\eta$ vertices in $C$.
    By~\autoref{algm:lem:classes}, $C$ has at most $2^{16}$ equivalence classes, and hence at most $2^{16}$ representatives.
    Every other vertex of $R(G)$ in $C$ is a chosen neighbour $\zeta(z, C)$ of a representative $z$ in another cell $C'$ with $C \in \cellneigh(z)$.
    Such a cell $C'$ lies in the $5 \times 5$ block centred at $C$, but not in one of its four corners
    (see~\autoref{fig:number-of-classes-a}).
    So there are at most $20$ such cells $C'$.
    Each of them has at most $2^{16}$ representatives, and each representative has at most one chosen neighbour in $C$.
    Hence $R(G)$ has at most $2^{16} + 20 \cdot 2^{16} = \eta$ vertices in $C$.
    Summing over all cells gives $|V(R(G))| \leq c \cdot \eta$.
    
    Next, we count the edges. Each edge of $R(G)$ is of one of two kinds.
    It either joins two vertices in the same cell, or it joins a representative $z$ to one of its chosen neighbours $\zeta(z, C')$.
    We assign each edge of the first kind to the cell containing both endpoints, and each edge of the second kind to the cell $C(z)$.
    It remains to count the edges assigned to a fixed cell $C$.
    Since $R(G)$ has at most $\eta$ vertices in $C$, at most $\binom{\eta}{2} \leq \eta^2$ edges of the first kind are assigned to $C$.
    For the second kind, each representative $z$ in $C$ has one chosen neighbour per cell in $\cellneigh(z)$, and $|\cellneigh(z)| \leq 13$ by~\autoref{algm:lem:cell-neighbours}.
    As $C$ has at most $2^{16}$ representatives, at most $13 \cdot 2^{16}$ edges of the second kind are assigned to $C$.
    Summing over all cells gives $|E(R(G))| \leq c \cdot (\eta^2 + 13 \cdot 2^{16}) = c \cdot \gamma$.
\end{proof}

The representative graph keeps only representatives and their chosen neighbours, so it may miss vertices whose edges have to be certified.
We next connect such vertices to their representatives.
\subparagraph*{Star Augmentation.}
Given a set $U\subseteq V(G)$, we augment the representative graph $R(G)$ by connecting each non-representative vertex $v\in U$ to its representative $r(v)$. Formally, the \emph{star augmentation} of $R(G)$ with respect to $U$ is the graph $R_U(G)$ with
\[
E(R_U(G)) \coloneqq E(R(G)) \cup \{\{v,r(v)\} \mid v\in U,\ v\neq r(v)\}.
\]
We call the added edges \emph{star edges}.
For each representative $z$, its star edges form a star centred at~$z$, whose leaves are the vertices of $U$ in the equivalence class of $z$.
Every star edge is an edge of $G$, since $v$ and $r(v)$ lie in the same cell. See~\autoref{fig:representative-graph} for an illustration.

The next lemma shows that the star augmentation approximately preserves
all distances between vertices of $U$.

\begin{lemma}\label{lemma:G-ast-2-2-spanner}
    Let $G$ be a UDG, let $U \subseteq V(G)$, and let $u, v \in U$ with
    $d \coloneqq \dist_G(u,v)$. Then $\dist_{R_U(G)}(u,v) \leq \left\lceil \tfrac{3}{2}d \right\rceil + 2.$
\end{lemma}
\begin{proof}
    Let $\pi_{u,v} = (u = p_0, p_1, \dots, p_d = v)$ be a shortest $u$--$v$ path in $G$, and let $m \coloneqq \lfloor d/2 \rfloor$.
    We build a $u$--$v$ walk in $R_U(G)$ and bound its length.
    Since every $u$--$v$ walk contains a $u$--$v$ path of at most the same length, this bounds $\dist_{R_U(G)}(u,v)$.
    Throughout, when we say two vertices are joined by an edge, we allow them to be the same vertex; in that case the step costs no edge.
    Remember that a vertex and its representative have the same cell neighbourhood.

    We split $\pi_{u,v}$ into the $m$ overlapping triples $p_{2i}, p_{2i+1}, p_{2i+2}$ for $i = 0, \dots, m-1$, each consisting of two edges.
    Consecutive triples share one vertex: the last vertex of one triple is the first vertex of the next.
    For each triple, we show that $R(G)$ has a walk from $r(p_{2i})$ to $r(p_{2i+2})$ with at most $3$ edges.
    Since the triples overlap, these walks join up into a single walk from $r(p_0)$ to $r(p_{2m})$.

    Fix a triple, and write $x = p_{2i}$, $y = p_{2i+1}$, $x' = p_{2i+2}$.
    The vertex $y$ may not be in $R(G)$, but its cell is a meeting point for $r(x)$ and $r(x')$.
    We define a vertex $a$ of $R(G)$ in $C(y)$ as follows.
    If $C(x) = C(y)$, let $a \coloneqq r(x)$.
    Otherwise $y$ is a neighbour of $x$ in another cell, so $C(y) \in \cellneigh(x) = \cellneigh(r(x))$, and we let $a \coloneqq \zeta(r(x), C(y))$ be the chosen neighbour of $r(x)$ in $C(y)$.
    In both cases, $a$ is a vertex of $R(G)$ in $C(y)$, and $r(x)$ and $a$ are joined by an edge in $R(G)$.
    We define $a'$ in the same way for $x'$.
    Now $a$ and $a'$ are both vertices of $R(G)$ in $C(y)$, so they are joined by an edge in $R(G)$.
    Hence $r(x), a, a', r(x')$ is a walk in $R(G)$ with at most $3$ edges.

    If $d$ is even, then $p_{2m} = v$, so the triples already give a walk from $r(u)$ to $r(v)$.
    If $d$ is odd, then $p_{2m} = p_{d-1}$, and the last edge $\{p_{d-1}, v\}$ is not covered by any triple.
    Let $x = p_{d-1}$.
    If $C(x) = C(v)$, then $r(x)$ and $r(v)$ lie in the same cell, so they are joined by an edge in $R(G)$
    Otherwise $C(v) \in \cellneigh(r(x))$, and $r(x), \zeta(r(x), C(v)), r(v)$ is a walk in $R(G)$ with at most $2$ edges,
    since $\zeta(r(x), C(v))$ and $r(v)$ lie in the same cell.

    Since $u, v \in U$, the star augmentation adds the star edges $\{u,r(u)\}$ and $\{r(v),v\}$.
    Our walk starts at $u$, takes the star edge to $r(u) = r(p_0)$, follows the walks of the $m$ triples to $r(p_{2m})$, then, if $d$ is odd, the walk for the last edge to $r(v)$, and finally takes the star edge to $v$.
    See \autoref{fig:G-ast-spanner} for an illustration.
    \figWalk{The shortest path $\pi_{u,v}$ from $u$ to $v$ in $G$ is shown in black. The corresponding walk in $R_U(G)$ uses representatives (blue) and chosen neighbours (purple).}{fig:G-ast-spanner}

    If $d$ is even, the walk thus has at most $3m + 2 = \frac{3}{2}d + 2$ edges.
    If $d$ is odd, it has at most $3m + 2 + 2 = 3 \cdot \frac{d-1}{2} + 4 = \frac{3d+5}{2}$ edges.
    For odd $d$ we have $\lceil \frac{3}{2}d \rceil = \frac{3d+1}{2}$, so in both cases $\dist_{R_U(G)}(u,v) \leq \lceil \frac{3}{2}d \rceil + 2$.
\end{proof}

In particular, $\dist_{R_U(G)}(u,v) \leq 2d$ whenever $d \geq 4$, since $\frac{3}{2}d + 2 \leq 2d$ for even $d \geq 4$ and $\frac{3d+5}{2} \leq 2d$ for odd $d \geq 5$.
Similarly, $\dist_{R_U(G)}(u,v) \leq 3d$ whenever $d \geq 2$.


\smallskip
While \autoref{lemma:G-ast-2-2-spanner} bounds stretch guarantees and \autoref{lemma:representative-bounds} bounds the number of edges in the representative graph, in the following lemma we show how the construction of the representative graph and its star augmentation can be used to get a partial $t$-spanner of the window and that it uses at most a constant number of edges per cell beyond the optimum.

\begin{lemma}
    \label{lem:dense-window-soln}
    For every window $W$ with $c$ non-empty cells and every $t \geq 4$, there exists a partial $t$-spanner $H$ of $W$ with $|E(H)| \leq \mathrm{OPT}(W) + \gamma \cdot c$, which can be constructed in polynomial time.
\end{lemma}
\begin{proof}
    To construct $H$, we apply the star augmentation to the window graph $G_W$, that is, we compute cell neighbourhoods and determine equivalence classes in $G_W$. For each equivalence class, we choose the representative to be amongst vertices of $U_W$, if there is at least one such vertex in the equivalence class. Otherwise, we choose the representative arbitrarily.
    For each representative, its adjacency list in $G_W$ supplies an arbitrary neighbour in every cell of its cell neighbourhood. In particular, $H \subseteq G_W$.

    We then add the edges between the selected vertices of the same cell, the edges between the representatives and their chosen neighbours, and the star edges for $U_W$.
    Each step requires only polynomially many operations in $|V(G)|$, so $H$ can be constructed in polynomial time.

    Note that the construction is the star augmentation $R_{U_W}(G_W)$ of the representative graph of $G_W$, where we only specify the choice of representatives. Since $G_W$ is a unit disk graph, by \autoref{lemma:G-ast-2-2-spanner} applied to $G_W$, we get that for any $u,v \in U_W$ there is a path in $H$ of length at most $\left\lceil \frac{3}{2} \dist_{G_W}(u,v)\right\rceil + 2$. For any $t \geq 4$ and $d \geq 1$ we have the inequality $\left\lceil \frac{3}{2} d\right\rceil + 2 \leq t\cdot d$, hence $H$ is a partial $t$-spanner of $W$.

    Now we show the upper bound on $|E(H)|$. Let us denote by
    $E^\ast$ and $E^R$ the edges created by the star augmentation and the rest respectively, that is 
    $E(H) = E^\ast \sqcup E^R$. By \autoref{lemma:representative-bounds} applied to $G_W$, whose vertices lie in the $c$ non-empty cells of $W$, we get
    $|E^R| \leq c \cdot \gamma$.
    For each equivalence class $K$ of $\sim$ in the window $W$, we set $u(K) \coloneqq |K \cap U_W|$. We can see that $|E^\ast \cap E(G[K])| \leq \max\{u(K) - 1, 0\}$, for any equivalence class $K$: either $K \cap U_W = \emptyset$, in which case $E^\ast \cap E(G[K])=\emptyset$, or we add one edge for each vertex of $K \cap U_W$ except for the chosen representative.
    Let us denote by $s$ the number of vertices of $U_W$ that were chosen as representative.  
   Hence, we have $\sum_{K} \max\{u(K) -1 , 0\} = |U_W| - s$, where the equality arises due to the fact that each vertex of $U_W$ is exactly in one equivalence class. 
Let $\mathrm{cc}(W)$ denote the number of connected components in $(U_W,A_W)$. 
        Any partial $t$-spanner of $W$ must contain a spanning forest, and therefore uses at least $|U_W| - \mathrm{cc}(W)$ edges. Since $s \geq \mathrm{cc}(W)$, we get that $\OPT(W) \geq |U_W| - \mathrm{cc}(W) \geq |U_W| - s\geq\sum_{K}|E^\ast \cap E(G[K])|=|E^\ast|$.

    By putting both bounds together we get $|E(H)| \leq |E^\ast| + |E^R| \leq \OPT(W) + c \cdot \gamma$, which is our desired upper bound.
\end{proof}
Note that the proof of \autoref{lem:dense-window-soln} restricts $t \geq 4$ due to single edges, where it gives
$\lceil3/2\rceil+2=4$ stretch factor. 
On longer paths the star solution is considerably better; we return to this in
\autoref{mix:sec}.

\autoref{lem:dense-window-soln} measures our construction against the optimum of a single window, which is all that the algorithm needs.
However, if we instead build the construction for the whole graph, that is, with $U = V(G)$, then~\autoref{lemma:representative-bounds} and \autoref{lemma:G-ast-2-2-spanner} give \autoref{thm:dense-spanner}, which holds for every unit disk graph.
\densethm*
\begin{proof}
    Let $H \coloneqq R_{V(G)}(G)$.
    By \autoref{lemma:representative-bounds}, $|E(R(G))| \leq \gamma \cdot c$, and every non-representative adds one star edge, so $|E(H)| \leq n + \gamma \cdot c$.
    By \autoref{lemma:G-ast-2-2-spanner} with $U = V(G)$, and since $\lceil \frac{3}{2}d \rceil + 2 \leq 2d + 2 \leq \alpha(d-1) + 4 \leq \alpha d + \beta$ for every $d \geq 1$, $H$ is an $(\alpha,\beta)$-spanner of $G$ too.
    As in the proof of \autoref{lem:dense-window-soln}, $H$ can be computed in polynomial time.
    Finally, a bounding box with side lengths $a, b \geq 2$ meets at most $(a/\sqrt{2}+2)(b/\sqrt{2}+2) \leq 3ab$ cells, so $c \leq 3h$.
\end{proof}
Since every connected spanning subgraph of a connected $n$-vertex graph has at least $n-1$ edges, the bound of \autoref{thm:dense-spanner} is optimal up to an additive term that depends only on the number of cells, that is, on the area covered by $G$, and not on~$n$.

\section{Algorithm and Analysis}
\label{algm:sec:main}\label{sec:global-cost}







In this section we prove the main theorem of this paper by presenting an EPTAS that, for every fixed integer $t\geq4$, constructs a $t$-spanner for a given unit disk graph $G$.
By \autoref{algm:lem:feasible}, for every shift $(a,b)$, combining partial $t$-spanners of the windows in $\mathcal W(a,b)$ gives a $t$-spanner of~$G$.
To obtain a near-optimal $t$-spanner, it therefore suffices to find a shift
for which this union has a near-optimal number of edges.
The theorem is restated for convenience.
\mainthm*
\begin{GrayBox}{\textsc{Algorithm} \texttt{Approx-Spanner }$(V,t,\epsilon)$}
\label{Approx-Spanner-algm}
\vspace{3pt}
\begin{enumerate}[itemsep=4pt]
    \item Construct the grid $\Gamma$, and fix constants
    $\eta \coloneqq 21\cdot 2^{16}, \gamma \coloneqq \eta^2+13\cdot 2^{16},f \coloneqq \left\lceil \frac{16 \cdot \gamma \cdot Q}{\epsilon}\right\rceil,$
    where $p=\left\lceil \frac{\sqrt{2}}{2}\,t \right\rceil + 2$, $w=\left\lceil \frac{12p}{\epsilon} \right\rceil$, and $Q=(w+2p)^2.$
    \item For every shift $(a,b)\in\{0,\dots,w-1\}^2$:
    \begin{enumerate}[itemsep=4pt, topsep=3pt]
        \item Compute the family $\mathcal W(a,b)$ of at most $n$ windows (\autoref{sec:shifted-window-families});
        \item If a window $W$ has at most $f$ vertices then solve it optimally using \autoref{algm:lem:brute}.
            Otherwise construct the solution $H_W$ from \autoref{lem:dense-window-soln}.
        \item Form $H_{a,b}$ as the union of these local solutions.
    \end{enumerate}
    \item Choose a shift
          \[
              (a^*,b^*)\in\operatorname*{arg\,min}_{(a,b)\in\{0,\dots,w-1\}^2}
              |E(H_{a,b})|,
          \]
          breaking ties arbitrarily, and return $H_{a^*,b^*}$.
\end{enumerate}
\end{GrayBox}
For a fixed shift $(a,b)$, let $H_W$ denote the solution constructed for
the window $W\in\mathcal W(a,b)$ by the algorithm. 
For a \emph{sparse} window (i.e., with at most $f$ vertices), $H_W$ is an optimal solution to $(G_W,A_W,t)$, and for a \emph{dense} window (i.e., with more than $f$ vertices), $H_W\coloneqq H$ is the solution from \autoref{lem:dense-window-soln}.
Define the graph $H_{a,b}$ as the union of these solutions over all windows in $\mathcal W(a,b)$:
\[
    H_{a,b}\coloneqq
    \left(V(G),
    \bigcup_{W\in\mathcal W(a,b)}E(H_W)
    \right).
\]

First, we show that the subgraph $H_{a^*,b^*}$ returned by the algorithm is a $t$-spanner of $G$.

\begin{lemma}\label{algm:lem:correctness}
    For every shift $(a,b)$ and $t \geq 4$, the graph $H_{a,b}$ constructed by
    {\em {\texttt{Approx-Spanner}}} is a $t$-spanner of $G$.
\end{lemma}

\begin{proof}
    The solution of a sparse window is an optimal partial $t$-spanner of the
    window, and the solution of every dense window is a partial $t$-spanner of
    the window by \autoref{lem:dense-window-soln}. The claim follows from
    \autoref{algm:lem:feasible}.
\end{proof}

We now bound the running time of the algorithm.

\begin{lemma}\label{algm:lem:running-time}
    The {\em {\texttt{Approx-Spanner}}} algorithm has running time
    $2^{\O(t^4/\epsilon^6)}\cdot n^{\O(1)}$.
\end{lemma}

\begin{proof}
    We have
    $p=\O(t)$, $w=\O(t/\epsilon)$, and
    $Q=\O(t^2/\epsilon^2)$.  Since $\gamma$ is a constant,
    then the definition of $f$ gives
    $f=\O(t^2/\epsilon^3)$. 
    Moreover, there are $w^2$ shifts and, as noted in \autoref{sec:shifted-window-families}, each family $\mathcal{W}(a,b)$ consists of at most $n$ windows.

    A sparse window contains at most $f$ vertices, so it is solved in time
    $2^{f^2}\cdot f^{\O(1)}$ by \autoref{algm:lem:brute}.
    A dense window, in contrast, contains more than $f$ vertices, with no upper bound in terms of $f$ alone. 
    However, the algorithm of \autoref{lem:dense-window-soln} constructs a partial $t$-spanner of the window of bounded size in
    $|V_W|^{\O(1)}\leq n^{\O(1)}$ time, with a polynomial exponent independent of $t$ and $\epsilon$.

    For each shift, computing $\mathcal{W}(a,b)$, forming their window graphs, and taking the union of their solutions require only polynomial time in $n$.
    Thus, accounting for at most $n$ windows in each of the $w^2$ shifts, the total running time is bounded by
    \[
        w^2n\left(2^{f^2}f^{\O(1)}+n^{\O(1)}\right)
        =2^{\O(t^4/\epsilon^6)}\cdot n^{\O(1)}.
    \]
    For every fixed $t$, the non-polynomial factor depends only on $\epsilon$, as required for an EPTAS.
\end{proof}

As the last step to show that the algorithm is an EPTAS, we need to prove that for the shift $(a^*,b^*)$, it holds that $|E(H_{a^*,b^*})|\leq(1+\epsilon)\mathrm{OPT}_t(G)$.

To do so we first bound the number of edges in $H_{a,b}$ for every shift $(a,b)$.
Then we show that there exists a shift $(a^*,b^*)$ for which this bound is close to $\mathrm{OPT}(G)$.

Recall from (\ref{algm:eq:number-window-cells}) that $Q$ is the number of cells of a window.
Let $\mathcal D(a,b)$ be the set of dense windows in $\mathcal W(a,b)$. The exact solutions
for sparse windows (\autoref{algm:lem:brute}) and the additive cost bound for dense windows (\autoref{lem:dense-window-soln}) give the following bound on the cost of their union.

\begin{observation}\label{algm:obs:cost-decomposition}
    For every shift $(a,b)$,
    \[
        |E(H_{a,b})|
        \leq \sum_{W\in\mathcal W(a,b)}\mathrm{OPT}(W)
        +\gamma Q\,|\mathcal D(a,b)|.
    \]
\end{observation}

\autoref{algm:obs:cost-decomposition} separates the cost analysis into two tasks.  First, for every shift, we
bound the additional cost $\gamma Q\,|\mathcal D(a,b)|$ caused by dense windows, in the following lemma.
Then we show that there exists a shift for
which the sum of the window optima is close to $\mathrm{OPT}(G)$. 


\begin{lemma}\label{algm:lem:cost}
    For every shift $(a,b)$,
    \[
        |E(H_{a,b})|
        \leq \sum_{W\in\mathcal{W}(a,b)}\mathrm{OPT}(W)
        +\frac{\epsilon}{2}\,\mathrm{OPT}(G).
    \]
\end{lemma}

\begin{proof}
    Fix a shift $(a,b)$. 
    Remember that a window $W$ is dense if $|V_W| >f$. Since $f=\left\lceil \frac{16\gamma Q}{\epsilon}\right\rceil$, each window $W\in\mathcal D(a,b)$  satisfies 
    \[
        \gamma Q\leq\frac{\epsilon}{16}f
        <\frac{\epsilon}{16}|V_W|.
    \]
    Summing this bound over the dense windows and applying
    \autoref{algm:obs:cost-decomposition} gives
    \[
        |E(H_{a,b})|
        \leq\sum_{W\in\mathcal W(a,b)}\mathrm{OPT}(W)
        +\frac{\epsilon}{16}\sum_{W\in\mathcal D(a,b)}|V_W|.
    \]
    By \autoref{algm:obs:overlap}, every vertex belongs to at most four
    windows of a fixed family, so
    $\sum_{W\in\mathcal D(a,b)}|V_W|\leq4n$.
    If $n\leq1$, then $G$ has no edges and the claimed bound is immediate.
    Otherwise, $G$ is connected and every $t$-spanner of $G$ is connected.
    Thus $\mathrm{OPT}(G)\geq n-1\geq n/2$, or equivalently
    $n\leq2\mathrm{OPT}(G)$. The additional term is therefore at most
    $\epsilon\mathrm{OPT}(G)/2$.
\end{proof}

It remains to find a shift for which the sum of the window optima is close
to $\mathrm{OPT}(G)$.

Let $H^*$ be an optimal $t$-spanner of $G$.
We compare the local optimum $\mathrm{OPT}(W)$ with the number of edges in
the restriction $H^*[V_W]$ of this global spanner.  The following lemma
shows that this restriction is a partial $t$-spanner of $W$, so its number of edges
is an upper bound on $\mathrm{OPT}(W)$. Note that $H^*[V_W]$ is not necessarily an optimal partial $t$-spanner of $W$.

\begin{lemma}\label{algm:lem:restriction}
    For every window $W$, the induced subgraph $H^*[V_W]$ is a partial
    $t$-spanner of $W$.  Consequently,
    \[
        \mathrm{OPT}(W)\leq |E(H^*[V_W])|.
    \]
\end{lemma}
\begin{proof}
    Let $\{u,v\} \in A_W$ and choose an endpoint, say $u$, whose cell lies in
    the core of $W$.  Since $H^*$ is a $t$-spanner and $\{u,v\} \in E(G)$,
    we have $\dist_{H^*}(u,v)\leq t$.  Because $C(u)$ lies in the core
    and $p\geq\left\lceil\frac{\sqrt{2}}{2}\,t\right\rceil$, applying
    \autoref{algm:cor:locality} to $H^*$ gives a certifying path entirely
    inside $W$, and this path is retained in $H^*[V_W]$.
    Thus $H^*[V_W]$ certifies every edge in $A_W$, is a partial
    $t$-spanner of $W$, and its edge count therefore upper-bounds
    $\mathrm{OPT}(W)$.
\end{proof}
Summing \autoref{algm:lem:restriction} over the windows of any fixed family
$\mathcal W(a,b)$ gives
\begin{equation}\label{algm:eq:sum-window-optima}
    \sum_{W\in\mathcal W(a,b)}\mathrm{OPT}(W)
    \leq\sum_{W\in\mathcal W(a,b)}|E(H^*[V_W])|.
\end{equation}
Although the cores of the windows in $\mathcal W(a,b)$ are disjoint, their
padded windows overlap (cf. \autoref{algm:obs:overlap}).  Consequently, the
right-hand side of \eqref{algm:eq:sum-window-optima} may count an edge of
$H^*$ more than once. Even so, among the shifts there is one for which
the total count exceeds $\mathrm{OPT}(G)$ by only a small fraction. The next
lemma finds such a shift by averaging over all shifted families.

Recall that the windows in $\mathcal W(a,b)$ are of the form $W(a+mw,b+nw)$, where $m,n\in\mathbb Z$.
Every integer $i$ can be written uniquely as $i=a+mw$ with
$a\in\{0,\ldots,w-1\}$, and similarly for $j$.
Thus, across all $w^2$ shifted families, each core $K(i,j)$ appears
at most once, as it can only be the core of $W(i,j)$ in the unique family
$\mathcal W(a,b)$ determined by these expressions, and it appears there exactly when it contains a vertex.  

\begin{lemma}\label{algm:lem:baker}
    There exists a shift $(a^*,b^*)\in\{0,\dots,w-1\}^2$ such that
    \[
        \sum_{W\in\mathcal W(a^*,b^*)}|E(H^*[V_W])|
        \leq
        \left(1+\frac{\epsilon}{2}\right)\mathrm{OPT}(G).
    \]
\end{lemma}
\begin{proof}
    Keep the optimal spanner $H^*$ fixed.  For each shift, we sum the
    numbers of edges in its window restrictions, counting an edge once
    for every {\em window} containing both of its endpoints.  We will show that the average of these sums over all $w^2$ shifts is small.
    Hence, at least one shift must have a sum no greater than this average.

    To bound the average, we count how often each edge contributes across
    all shifts and windows.  We begin by counting windows containing a
    fixed cell, and then use this count to bound the contributions of each edge.

    Fix a cell $C_{q,r}$.  By the definition of $W(i,j)$, it contains
    $C_{q,r}$ precisely when
    \[
        i\in\{q-w+1-p,\ldots,q+p\},\qquad
        j\in\{r-w+1-p,\ldots,r+p\}.
    \]
    There are $w+2p$ possible column indices and, independently, $w+2p$
    possible row indices for windows that contain cell $C_{q,r}$.
    Since every window belongs to at most one shifted family, over all shifts together, at most
    $(w+2p)^2=Q$ windows contain $C_{q,r}$.

    Now fix an edge $\{x,y\} \in E(H^*)$.  It is counted in
    $E(H^*[V_W])$ only when both of its endpoints belong to $V_W$.
    Such a window contains both $C(x)$ and $C(y)$. At most $Q$ windows contain $C(x)$ across all shifts, so each
    edge of $H^*$ is
    counted at most $Q$ times.  Summing the edge counts of all restrictions
    therefore gives
    \[
        \sum_{(a,b) \in \{0,1, \dots,w-1\}^2}\ \sum_{W\in\mathcal W(a,b)}
        |E(H^*[V_W])|
        \leq Q\,|E(H^*)|
        =Q\,\mathrm{OPT}(G).
    \]
    Dividing by the number $w^2$ of shifts, we get that the average total
    restriction cost is at most $(Q/w^2)\mathrm{OPT}(G)$.
    Therefore, at least one shift $(a^*,b^*)$ has cost no greater
    than this average, that is
    \[
        \sum_{W\in\mathcal W(a^*,b^*)}|E(H^*[V_W])|
        \leq \frac{Q}{w^2}\,\mathrm{OPT}(G).
    \]
    It remains to bound the factor $Q/w^2$.  Recall that
    $w=\lceil12p/\epsilon\rceil$, so $2p/w\leq\epsilon/6$.
    Using $Q=(w+2p)^2$ and $0<\epsilon\leq1$, we obtain
    \[
        \begin{aligned}
            \frac{Q}{w^2}
            &=\left(1+\frac{2p}{w}\right)^2
            \leq\left(1+\frac{\epsilon}{6}\right)^2
            =1+\frac{\epsilon}{3}+\frac{\epsilon^2}{36}
            \leq1+\frac{\epsilon}{2}.
        \end{aligned}
    \]
    Substituting this into the bound for the chosen shift proves the claim.
\end{proof}

By \eqref{algm:eq:sum-window-optima}, the good shift also bounds the sum of
the window optima, which is the remaining term in \autoref{algm:lem:cost}.


\begin{corollary}\label{algm:cor:good-shift}
    There exists a shift $(a^*,b^*)$ satisfying
    \[
        \sum_{W\in\mathcal W(a^*,b^*)}\mathrm{OPT}(W)
        \leq\left(1+\frac{\epsilon}{2}\right)\mathrm{OPT}(G).
    \]
\end{corollary}

The cost bounds are now in place. 



\begin{proof}[Proof of \autoref{thm:main}]
    By \autoref{algm:lem:correctness}, every graph $H_{a,b}$ considered by the
    algorithm is a $t$-spanner. Let $(a^*,b^*)$ be the shift from
    \autoref{algm:cor:good-shift}. Applying \autoref{algm:lem:cost} to this shift
    gives
    \[
        |E(H_{a^*,b^*})|
        \leq \sum_{W\in\mathcal W(a^*,b^*)}\mathrm{OPT}(W)
        +\frac{\epsilon}{2}\mathrm{OPT}(G)
        \leq (1+\epsilon)\mathrm{OPT}(G).
    \]
    The algorithm returns a graph with no more edges than
    $H_{a^*,b^*}$. The running-time bound follows
    from \autoref{algm:lem:running-time}.
\end{proof}

\section{Generalizations}
In this section, we propose several extensions of \autoref{thm:main}.
More specifically, in \autoref{mix:sec} we extend our main result to $(2,2)$-spanners and $(3,1)$-spanners, while in \autoref{sec:higher-dim} we extend to higher dimensions and fat objects.

\subsection{An EPTAS for Mixed Stretch}
\label{mix:sec}


In this section we extend the main result from multiplicative stretch $t$
to mixed stretch $(\alpha,\beta)$.
We write $\OPT_{\alpha,\beta}(G)$ for the minimum number of edges of an
$(\alpha,\beta)$-spanner of $G$.
Throughout this section, $\alpha\geq2$ and $\beta\geq0$ are integers with $\alpha+\beta\geq4$.
Our main result for mixed stretch is the following theorem, which in particular covers $(2,2)$- and $(3,1)$-spanners, and for $\beta=0$
it contains \autoref{thm:main} as the special case $t=\alpha\geq4$.

\begin{theorem}\label{mix:thm:main}
    For all such integers $\alpha$ and $\beta$, \textsc{Minimum $(\alpha,\beta)$-Spanner} on unit disk graphs given by their geometric representation admits an EPTAS.
    More precisely, there is an algorithm that, given a multiset $V \subset \mathbb{R}^2$ of $n$ points, the integers $\alpha \ge 2$ and $\beta \ge 0$, such that $\alpha + \beta \ge 4$, and a real number $\epsilon>0$, computes an $(\alpha,\beta)$-spanner $H$ of $G=\mathrm{UDG}(V)$ with
    $|E(H)|\leq(1+\epsilon)\cdot\OPT_{\alpha,\beta}(G)$
    in time $2^{O(\alpha^4 (\beta+1)^8 / \epsilon^{14})}\cdot n^{\O(1)}$.
\end{theorem}
To see why the algorithm \texttt{Approx-Spanner} does not directly work for mixed stretch, recall that for purely multiplicative stretch, it suffices to certify every edge by \autoref{algm:lem:edgewise}, and this is the main property exploited by the algorithm.
With an additive term however, this rule fails.
Generalizing the notion of a certificate, we call a $u$--$v$ path with at most $\alpha \cdot \dist_G(u,v)+\beta$ edges a \emph{certificate} of stretch $(\alpha,\beta)$ for the pair $(u,v)$.
Concatenating certificates of stretch $(\alpha,\beta)$ for the edges of a shortest path of length $d$ only gives the bound $(\alpha+\beta)\,d$, since $\beta$ is paid once per edge instead of once per pair of vertices.
Hence, for a mixed stretch, we have to certify every pair of vertices directly.
For a pair at distance at most a fixed threshold $q$, the required path has at most $\alpha q+\beta$ edges, which is again a constant.
Such {\em close} 
pairs can therefore be handled by \texttt{Approx-Spanner},
with windows large enough to contain paths with $L\coloneqq\alpha q+\beta$ edges.
Note that $L$ is not a stretch and only determines the size of the windows, while every close pair $(u,v)$ still has to be certified by a path with at most $\alpha\cdot\dist_G(u,v)+\beta$ edges.
However, not all vertex pairs are close. Two vertices can be at distance up to $n-1$, and handling such {\em far} pairs in the same way would require windows of unbounded size and running time exponential in $n$.
As a result, far pairs will be handled differently.

\medskip
We first handle the close pairs.
For an integer $q\geq1$, let
\[
    S_q\coloneqq\{(u,v):1\leq\dist_G(u,v)\leq q\}
\]
be the set of pairs of distinct vertices of $G$ at distance at most $q$.
Since distances are symmetric, the order of the vertices in a pair does not matter, so we keep only one of $(u,v)$ and $(v,u)$ in $S_q$.
We write pairs with parentheses to distinguish them from edges.
Moreover, let $\OPT^{\leq q}_{\alpha,\beta}(G)$ denote the minimum number of edges of a solution to the instance $(G,S_q,\alpha,\beta)$ of \textsc{Partial $(\alpha,\beta)$-Spanner}.
We call such a solution a \emph{partial $(\alpha,\beta)$-spanner} for $S_q$.
Since every $(\alpha,\beta)$-spanner of $G$ is a partial $(\alpha,\beta)$-spanner for $S_q$, we have
\begin{equation}\label{mix:eq:local-benchmark}
    \OPT^{\leq q}_{\alpha,\beta}(G)\leq\OPT_{\alpha,\beta}(G).
\end{equation}
The next lemma shows that the algorithm of \autoref{thm:main} computes a near-optimal partial $(\alpha,\beta)$-spanner for $S_q$.
To avoid repeating the whole analysis, its proof only mentions the steps of \autoref{sec:localization-via-windows}, \autoref{sec:solving-window}, and \autoref{sec:global-cost} that change and explains why the corresponding arguments still hold.

\begin{lemma}\label{mix:lem:short}
    Let $q\geq1$ be an integer, let $\epsilon>0$, and let $L\coloneqq\alpha q+\beta$ be the maximum number of edges of a certificate of a pair in $S_q$.
    There is an algorithm that computes a partial $(\alpha,\beta)$-spanner $H$ for $S_q$ with
    $|E(H)|\leq(1+\epsilon)\OPT^{\leq q}_{\alpha,\beta}(G)$ in time
    $2^{\O(L^4/\epsilon^6)}\cdot n^{\O(1)}$.
\end{lemma}

\begin{proof}
    We run the algorithm \texttt{Approx-Spanner} of \autoref{sec:global-cost} with the following modifications.

    Since certifying edges no longer suffices, a window is now responsible for vertex pairs instead of edges, and as the endpoints of such a pair are no longer adjacent, we enlarge the padding to
    \[
        p\coloneqq\Bigl\lceil\frac{\sqrt2}{2}\,L\Bigr\rceil+\bigl\lceil\sqrt2\,q\bigr\rceil,
    \]
    and define the constants $w$, $Q$, and $f$ from $p$ as before.
    For $q=1$, this is exactly the padding of the main algorithm.
    For a window $W$ with core $K$, its \emph{covered pairs} are the pairs of $S_q$ with at least one endpoint in the core,
    \[
        A^q_W\coloneqq\{(u,v)\in S_q : C(u)\in K \text{ or } C(v)\in K\},
    \]
    and $U^q_W$ is the set of endpoints of the covered pairs.
    The window instance is now $(G_W,A^q_W,\alpha,\beta)$, which asks for a partial  $(\alpha,\beta)$-spanner of the covered pairs.

    Every pair $(u,v)\in S_q$ is covered by at least one window, for instance the window whose core contains $C(u)$, so as in \autoref{algm:lem:feasible}, the union 
    of partial $(\alpha,\beta)$-spanners of the windows of a family is a partial $(\alpha,\beta)$-spanner for $S_q$.

    As in \autoref{algm:cor:locality}, the new padding keeps every certificate of a covered pair $(u,v)$ inside $W$.
    Such a certificate has at most $\alpha \cdot \dist_G(u,v)+\beta\leq L$ edges, so each of its vertices $y$ is at distance at most $L/2$ from $u$ or $v$, say from $u$.
    Applying \autoref{algm:lem:locality} to $(u,y)$ and $(u,v)$ shows that $C(y)$ is at $\Gamma$-distance at most $\lceil\frac{\sqrt2}{2}\,L\rceil+\lceil\sqrt2\,q\rceil=p$ from both $C(u)$ and $C(v)$, so $C(y)$ lies in $W$.

   With the padding fixed, we solve the window instances as before.
    For sparse windows, we solve $(G_W,A^q_W,\alpha,\beta)$ optimally by the exhaustive search of \autoref{algm:lem:brute}.

    For dense windows, we use the construction of \autoref{lem:dense-window-soln} with $U^q_W$ in place of $U_W$.
    A shortest path of a covered pair $(u,v)$ stays within $q$ edges from $u$ and hence inside $W$, so $\dist_{G_W}(u,v)=\dist_G(u,v)$.
    Thus, by \autoref{lemma:G-ast-2-2-spanner}, every pair $(u,v)\in A^q_W$ is connected by a path with at most $\lceil \frac32\dist_G(u,v)\rceil+2$ edges, and this is at most $\alpha \cdot \dist_G(u,v)+\beta$ since $\alpha\geq2$ and $\alpha+\beta\geq4$.

    The size bound of \autoref{lem:dense-window-soln} also holds, with the optimum of the window instance in place of $\OPT(W)$, since that proof compares the star edges only with a spanning forest that every feasible solution must contain.

     The averaging argument of \autoref{algm:lem:baker} is unchanged.
    \autoref{algm:lem:cost} only uses $\OPT\geq n-1$, which still holds since $S_q$ contains all pairs of adjacent vertices, and hence every partial $(\alpha,\beta)$-spanner for $S_q$ is connected.
    
    Observe that $L\geq2q$, which implies that the padding $p=\lceil\frac{\sqrt2}{2}L\rceil+\lceil\sqrt2 q\rceil$ is at most twice $\lceil\frac{\sqrt2}{2}L\rceil+2$, which is the padding of \texttt{Approx-Spanner} with $L$ in place of $t$, so the running time is the same as the one of \autoref{algm:lem:running-time} with $L$ in place of $t$ up to a constant factor in the exponent.
\end{proof}

\autoref{mix:lem:short} handles all pairs of distance at most $q$, but not the far pairs, as a long path between a far pair cannot be certified in one go.
So we cut it into pieces, certify each piece separately, and glue the pieces together.
By the additive term of the stretch, certificate of a piece may use $\beta$ extra edges.
However, with more pieces, we pay these extra edges more than once, which in total is more than what the stretch allows.
To make up for these extra edges, we let the path pass through a region where our construction for dense windows routes it with mixed stretch roughly $(3/2,2)$, which is more efficient than $(\alpha,\beta)$.
There it saves about half an edge per edge of the path (since $\alpha+\beta \geq 4$), so if this part of the path is a bit longer than $2\beta$ edges, the saved edges make up for the extra ones.
So $\beta$ decides 
how large $q$ is.

\subparagraph*{Parameters.}
The construction depends on four integers, which we fix now and whose roles we explain as we proceed.
Here, $\gamma=\eta^2+13\cdot2^{16}$ is the constant of \autoref{lemma:representative-bounds} that bounds the number of edges of a representative graph per cell.
\begin{equation}\label{mix:eq:params}
    \delta \coloneqq2\beta+5,\qquad
    \delta^\Gamma\coloneqq2\delta+2,\qquad
    D\coloneqq\left\lceil\frac{16\cdot \delta^\Gamma \cdot \gamma}{\epsilon}\right\rceil,\qquad
    q\coloneqq2(D+4 \delta)^2.
\end{equation}

\begin{figure}[t]
    \centering
    \includegraphics[width=.5\textwidth]{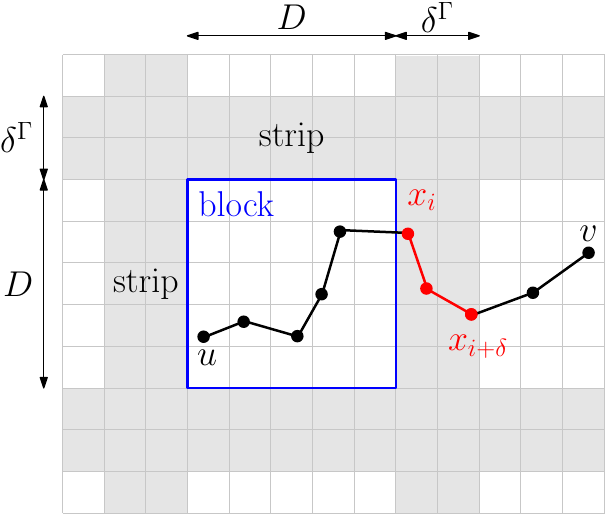}
    \caption{The strip pattern $\mathcal{S}(a,b)$ of one shift. The strips (gray) have width $\delta^\Gamma$ and cut the grid into blocks of $D\times D$ cells. A long shortest $u$--$v$ path has to leave its block, and then it contains $\delta+1$ consecutive vertices $x_i,\dots,x_{i+\delta}$ inside a strip (red), where the strip solution routes it with stretch roughly $3/2$.}
    \label{mix:fig:strips}
\end{figure}

\subparagraph*{Strips.}
A \emph{strip} is a set of $\delta^\Gamma$ consecutive columns or $\delta^\Gamma$ consecutive rows of the grid $\Gamma$.
For a shift $(a,b)\in\{0,\ldots,D+ \delta^\Gamma -1\}^2$, we define its \emph{strip pattern} as
\[
    \mathcal{S}(a,b)\coloneqq\bigl\{C_{i,j} :
        ((i-a)\bmod (D+\delta^\Gamma))< \delta^\Gamma \ \text{ or }\ ((j-b)\bmod (D+\delta^\Gamma))<\delta^\Gamma\bigr\}.
\]
The cells that do not lie in any strip form squares of $D\times D$ cells, which we call \emph{blocks} (see \autoref{mix:fig:strips} for an illustration).
Note that this shift is independent of the shifts of the window families used in \autoref{mix:lem:short}.


\begin{lemma}\label{mix:lem:long-paths}
    For every shift $(a,b)\in\{0,\ldots,D+ \delta^\Gamma -1\}^2$ and every $u,v \in V(G)$ with $\dist_G(u,v)\geq q$, every shortest $u$--$v$ path contains $\delta + 1$ consecutive vertices whose cells lie in $\mathcal{S}(a,b)$.
\end{lemma}

\begin{proof}
    Let $\pi$ be a shortest $u$--$v$ path with lowest number of consecutive vertices whose cells lie in $\mathcal{S}(a,b)$, and suppose for a contradiction that no $\delta +1$ consecutive vertices of $\pi$ are in cells contained in $\mathcal{S}(a,b)$, as otherwise we have proved the lemma.

    We call a vertex a \emph{strip vertex} if its cell lies in $\mathcal{S}(a,b)$, and a \emph{block vertex} otherwise.
    By assumption, every maximal sequence of consecutive strip vertices of $\pi$ has at most $\delta$ vertices, and since $\pi$ has $\dist_G(u,v)+1\geq q+1>\delta$ vertices, it contains at least one block vertex.

    We first show that $\pi$ does not cross any strip. Assume that it indeed crosses a strip, and denote by $x$ and $y$ the last block vertex before and the first block vertex after crossing it, so that all vertices between $x$ and $y$ are strip vertices.
    Then $\dist_{\Gamma}(C(x),C(y)) \geq \delta^\Gamma+1=2\delta+3$, and by~\autoref{algm:obs:cell-dist}, there are at least $\delta+2$ edges between $x$ and $y$ on $\pi$. As a result at least $\delta+1$ consecutive vertices of $\pi$ are in the strip, which contradicts our assumption.
    Moreover, since different blocks are separated by a strip, all block vertices of $\pi$ lie in the same block.
    On the other hand, every strip vertex of $\pi$ is at most $\delta$ edges away from a block vertex of $\pi$, as otherwise $\pi$ has $\delta+1$ consecutive strip vertices.
    So, by~\autoref{algm:obs:cell-dist}, all strip vertices of $\pi$ lie in cells at $\Gamma$-distance at most $2\delta$ from this block.

    Putting these observations together, we conclude that all vertices of $\pi$ lie in a square of $(D+4\delta)\times(D+4\delta)$ cells.
    Since every cell induces a clique (\autoref{algm:obs:clique}), the shortest path $\pi$ contains at most two vertices of each cell, so we
    get $\dist_G(u,v)+1\leq2(D+4\delta)^2=q$, which contradicts $\dist_G(u,v)\geq q$.
\end{proof}

\smallskip
Let $V_{\mathcal{S}(a,b)}\coloneqq\{u \in V(G) : C(u) \in \mathcal{S}(a,b)\}$ be the set of vertices whose cells lie in $\mathcal{S}(a,b)$, and let $G_{\mathcal{S}(a,b)}\coloneqq G[V_{\mathcal{S}(a,b)}]$.
The \emph{strip solution} of $\mathcal{S}(a,b)$ is the star augmentation $R_{V_{\mathcal{S}(a,b)}}(G_{\mathcal{S}(a,b)})$ of the representative graph of $G_{\mathcal{S}(a,b)}$.
A path of $G$ whose vertices all lie in cells of $\mathcal{S}(a,b)$ is a path of $G_{\mathcal{S}(a,b)}$, so applying \autoref{lemma:G-ast-2-2-spanner} to $G_{\mathcal{S}(a,b)}$ gives the following.
\begin{corollary}\label{mix:lem:strip-route}
    For every shift $(a,b)\in\{0,\ldots,D+ \delta^\Gamma -1\}^2$ and every path $\pi$ in $G$ whose vertices all lie in cells of $\mathcal{S}(a,b)$, the strip solution of $\mathcal{S}(a,b)$ contains a path $\pi'$ between the endpoints of $\pi$ with $|E(\pi')| \leq\lceil3|E(\pi)|/2\rceil+2$.
\end{corollary}

By \autoref{mix:lem:long-paths} and \autoref{mix:lem:strip-route}, every shortest path with at least $q$ edges has a subpath with $\delta$ edges that the strip solution routes with at most $\lceil3\delta/2\rceil+2$ edges, instead of the $\alpha \delta+\beta$ edges allowed by the target stretch.
Since $\delta=2\beta+5$, it implies that
\begin{equation}\label{mix:eq:saving}
    \alpha \delta-\left\lceil\frac{3\delta}{2}\right\rceil
    \geq2\delta-\frac{3\delta+1}{2}=\frac{\delta-1}{2}=\beta+2 .
\end{equation}
In \autoref{mix:lem:global}, this saving will let us certify far pairs by induction on their distance.

Finally, by averaging over the shifts as in \autoref{algm:lem:baker}, we show that for a suitable shift the strip solution has only a small fraction of the edges of an optimal solution.

\begin{lemma}\label{mix:lem:strip-cost}
    There is a shift $(a^*,b^*) \in\{0,\ldots,D+ \delta^\Gamma -1\}^2$ such that the strip solution of $\mathcal{S}(a^*,b^*)$ has at most $\frac{\epsilon}{2}\OPT_{\alpha,\beta}(G)$ edges.
    Such a shift can be found in time $(D+\delta^\Gamma)^2\cdot n^{\O(1)}$.
\end{lemma}
\begin{proof}
    Fix a shift $(a,b)$, and let $c_{\mathcal{S}(a,b)}$ be the number of occupied cells in $\mathcal{S}(a,b)$.
    By \autoref{lemma:representative-bounds}, 
    the strip solution has at most $|V_{\mathcal{S}(a,b)}|+\gamma\cdot c_{\mathcal{S}(a,b)}$ edges.
    Remember that there are a total of $(D+\delta^\Gamma)^2$ shifts, and a fixed cell lies in $\mathcal{S}(a,b)$ for at most a $\frac{2\delta^\Gamma}{D+\delta^\Gamma}$ fraction of the shifts.
    This is because a cell lies in a vertical strip for $\delta^\Gamma$ of the $D+\delta^\Gamma$ values of $a$, and in a horizontal strip for $\delta^\Gamma$ of the values of $b$.
    Recall that $c\leq n$, where $c$ is the number of occupied cells of $G$, that $\gamma\geq1$, that $\OPT_{\alpha,\beta}(G)\geq n-1\geq n/2$ for $G$ connected with $n\geq2$, and that $D\geq16\delta^\Gamma\gamma/\epsilon$ by~\eqref{mix:eq:params}.
    Hence, by averaging over all shifts as in \autoref{algm:lem:baker}, some shift $(a^*,b^*)$ yields a strip solution with at most
    \[
        \frac{2\delta^\Gamma}{D+\delta^\Gamma}\bigl(n+\gamma\cdot c\bigr)
        \leq\frac{4\delta^\Gamma\gamma}{D}\,n
        \leq\frac{8\delta^\Gamma\gamma}{D}\,\OPT_{\alpha,\beta}(G)
        \leq\frac{\epsilon}{2}\,\OPT_{\alpha,\beta}(G).
    \]
    We find such a shift by constructing the strip solution for all $(D+\delta^\Gamma)^2$ shifts and keeping the smallest one.
\end{proof}

We summarize our approach in the following algorithm.

\begin{GrayBox}{\textsc{Algorithm} \texttt{Approx-Mixed-Spanner }$(V,\alpha,\beta,\epsilon)$}
\label{mix:algm}
\vspace{3pt}
\begin{enumerate}[itemsep=4pt]
    \item Construct the grid $\Gamma$, and fix constants $\eta \coloneqq 21\cdot 2^{16}$, $\gamma \coloneqq \eta^2+13\cdot 2^{16}$, $\delta \coloneqq 2\beta+5$, $\delta^\Gamma \coloneqq 2\delta+2$, $D \coloneqq \left\lceil \frac{16\cdot\delta^\Gamma\cdot\gamma}{\epsilon}\right\rceil$, and $q \coloneqq 2(D+4\delta)^2$.
    \item Compute a partial $(\alpha,\beta)$-spanner $H'$ for $S_q$ by running \texttt{Approx-Spanner} with the
          modifications of \autoref{mix:lem:short} and
          accuracy $\epsilon/2$.
    \item Choose a shift
          \[
              (a^*,b^*)\in\operatorname*{arg\,min}_{(a,b)\in\{0,\dots,D+\delta^\Gamma-1\}^2}
              |E(H_{a,b})|,
          \]
          where $H_{a,b}\coloneqq\bigl(V(G), E(H') \cup E(R_{V_{\mathcal{S}(a,b)}}(G_{\mathcal{S}(a,b)}))\bigr)$,
          breaking ties arbitrarily, and return $H_{a^*,b^*}$.
\end{enumerate}
\end{GrayBox}
\begin{lemma}\label{mix:lem:global}
    For every shift $(a,b)\in\{0,\ldots,D+ \delta^\Gamma -1\}^2$, the graph $H_{a,b}$ constructed by \texttt{Approx-Mixed-Spanner} is an $(\alpha,\beta)$-spanner of $G$.
\end{lemma}
\begin{proof}
    Fix a shift $(a,b) \in\{0,\ldots,D+ \delta^\Gamma -1\}^2$, let $H\coloneqq H_{a,b}$, and let $u,v \in V(G)$. We prove $\dist_{H}(u,v)\leq\alpha d+\beta$ by induction on $d \coloneqq \dist_G(u,v)$.
    If $d=0$, there is nothing to show, and if $1\leq d\leq q$, the claim holds since $H'\subseteq H$ is a partial $(\alpha,\beta)$-spanner for $S_q$ by \autoref{mix:lem:short}.

    Let $d>q$ and fix a shortest path $(u=x_0,\ldots,x_d=v)$ in $G$.
    By \autoref{mix:lem:long-paths}, there is
    an index $i$ such that $x_i,\ldots,x_{i+\delta}$ all lie in cells of $\mathcal{S}(a,b)$.
    The subpaths from $u$ to $x_i$ and from $x_{i+\delta}$ to $v$ are shortest
    paths of lengths $i$ and $d-i-\delta$, both smaller than $d$, so the induction hypothesis applies to their endpoints.
    Applying \autoref{mix:lem:strip-route} to the middle part $(x_i,\ldots,x_{i+\delta})$, we obtain
    \[
        \begin{aligned}
        \dist_H(u,v)
        &\leq(\alpha i+\beta)
          +\left(\left\lceil\tfrac{3\delta}{2}\right\rceil+2\right)
          +\bigl(\alpha(d-i-\delta)+\beta\bigr)\\
        &=\alpha d+\beta-\left(\alpha \delta-\left\lceil\tfrac{3\delta}{2}\right\rceil-\beta-2\right)
        \;\leq\;\alpha d+\beta,
        \end{aligned}
    \]
    where the last step is \eqref{mix:eq:saving}.
\end{proof}

\begin{proof}[Proof of \autoref{mix:thm:main}]
    We may assume that $G$ is connected and $n\geq2$, as otherwise we treat each
    component separately. By \autoref{mix:lem:global}, \texttt{Approx-Mixed-Spanner} returns an $(\alpha,\beta)$-spanner $H_{a^*,b^*}$.
    By \autoref{mix:lem:short} and \eqref{mix:eq:local-benchmark},
    $|E(H')|\leq(1+\epsilon/2)\OPT_{\alpha,\beta}(G)$, and by
    \autoref{mix:lem:strip-cost}, some shift has a strip solution with at most $\frac\epsilon2\OPT_{\alpha,\beta}(G)$ edges.
    Since $(a^*,b^*)$ minimizes $|E(H_{a,b})|$, adding both bounds gives $|E(H_{a^*,b^*})|\leq(1+\epsilon)\OPT_{\alpha,\beta}(G)$.

    For the running time, $\delta^\Gamma=\O(\beta+1)$ and $\gamma$ is a constant, so
    $D=\O((\beta+1)/\epsilon)$, $q=\O((\beta+1)^2/\epsilon^2)$, and
    $L=\alpha q+\beta=\O(\alpha(\beta+1)^2/\epsilon^2)$.
    \autoref{mix:lem:short} takes $2^{\O(L^4/\epsilon^6)}\cdot n^{\O(1)}$ time, and
    \autoref{mix:lem:strip-cost} takes $(D+\delta^\Gamma)^2\cdot n^{\O(1)}$ time.
    Hence, the total running time is $f(\alpha, \beta, \epsilon) \cdot n^{\O(1)}$ for $f(\alpha, \beta, \epsilon) \coloneqq (D+\delta^\Gamma)^2 + 2^{\O(L^4/\epsilon^6)}=2^{O(\alpha^4 (\beta+1)^8 / \epsilon^{14})}$. 
\end{proof}

\subsection{Extension to Higher Dimensions and Fat Objects}
\label{sec:higher-dim}
In this section, we show that for every fixed dimension $d \geq 2$, the
algorithm \texttt{Approx-Spanner} extends to \emph{unit ball graphs} in
$\mathbb{R}^d$, that is, to graphs whose vertices are points of
$\mathbb{R}^d$ and two vertices are adjacent if and only if their
Euclidean distance is at most $2$.
We first present the extension for the multiplicative stretch $t \geq 4$ of
\autoref{thm:main}, and at the end of the section, we explain how the EPTAS for
mixed stretch of \autoref{mix:sec} extends in the same way.
This extension is possible because the geometry of the plane affects our
construction in only a few places, namely the side length of the grid cells
(\autoref{algm:obs:clique} and \autoref{algm:obs:cell-dist}),
the number of cells that may contain neighbours of a vertex
(\autoref{algm:lem:cell-neighbours}), and the size and overlap of the windows
(\autoref{algm:obs:overlap} and \autoref{algm:lem:baker}).
The remaining arguments are purely combinatorial.
In particular, the stretch guarantee of the star augmentation
(\autoref{lemma:G-ast-2-2-spanner}) and the lower bound on $\mathrm{OPT}(W)$ in
\autoref{lem:dense-window-soln} only use the fact that every cell induces a
clique and that the neighbours of a vertex lie in a bounded number of nearby
cells.
Both properties remain true in $\mathbb{R}^d$ if we use cubes of side length
$2/\sqrt{d}$ as cells (\autoref{hd:obs:cell-dist} and \autoref{hd:lem:cell-neighbours}).
Rather than repeating the proofs of
\autoref{sec:localization-via-windows}, \autoref{sec:solving-window}, and \autoref{algm:sec:main}, we
list the quantities that depend on~$d$, state how each bound changes, and
explain why the remaining arguments apply without modification. 


In the remainder of this section, we go through the ingredients of the algorithm, following the same order as in
\autoref{sec:localization-via-windows}, \autoref{sec:solving-window}, and \autoref{algm:sec:main}.
For each of them, we explain where the dimension enters and how the
corresponding bound changes.

\subparagraph*{Grid and locality.}
In $\R^2$, we used the axis-parallel grid $\Gamma$ with squares
of side length $\sqrt{2}$, because we wanted every cell to have diameter $2$
and consequently to induce a clique.
In $\mathbb{R}^d$, the maximum distance between two points on or inside a
$d$-dimensional cube is $s \sqrt{d}$, where $s$ is the side length of the cube.
Since we still want diameter 2 in $\R^d$, we need $s \sqrt{d} = 2$.
Thus, we now let $\Gamma$ be the axis-parallel grid partitioning $\mathbb{R}^d$ into
$d$-dimensional cubes of side length $2/\sqrt{d}$.
For $\mathbf{i} = (i_1, \dots, i_d) \in \mathbb{Z}^d$, the cell
$C_{\mathbf{i}}$ is the cube
$$\prod_{j=1}^{d} \bigl[\tfrac{2}{\sqrt{d}}\, i_j, \tfrac{2}{\sqrt{d}}(i_j+1)\bigr],$$
and the $\Gamma$-distance between two cells is the $L_\infty$ distance of their
indices, that is,
$$\dist_\Gamma(C_{\mathbf{i}}, C_{\mathbf{i}'}) \coloneqq \max_{j \in [d]} |i_j - i'_j|.$$
As in $\R^2$, we translate $V$ such that no vertex lies on a cell
boundary.
Since every cell has diameter $\sqrt{d} \cdot 2/\sqrt{d} = 2$, the vertices in
a cell still form a clique, so \autoref{algm:obs:clique} holds without
change.

The trade-off of this choice is that the cells become smaller as $d$ grows.
Hence, the endpoints of an edge, which are at Euclidean distance at most $2$,
may now lie in cells at larger $\Gamma$-distance.
Two cells at $\Gamma$-distance at least $\lceil \sqrt{d}\,\rceil + 1$ are
separated in some coordinate by Euclidean distance at least
$\lceil \sqrt{d}\,\rceil \cdot 2/\sqrt{d} \geq 2$, and since no vertex lies on
a cell boundary, they cannot contain the endpoints of an edge.
This gives the following analogue of \autoref{algm:obs:cell-dist}.

\begin{observation}\label{hd:obs:cell-dist}
    For every $\{u,v\} \in E(G)$, it holds that
    $\dist_\Gamma(C(u), C(v)) \leq \lceil \sqrt{d}\,\rceil$.
\end{observation}

For the same reason, certificates may now pass through more cells.
Every vertex on a path with at most $t$ edges starting at $u$ lies within
Euclidean distance $2t$ of $u$, and since the side length of each cell is
$2/\sqrt{d}$, this distance now corresponds to
$\lceil 2t \cdot \sqrt{d}/2 \rceil = \lceil \sqrt{d}\, t \rceil$
cells in each coordinate.
Apart from this computation and the use of \autoref{hd:obs:cell-dist}, the proofs of
\autoref{algm:lem:locality} and \autoref{algm:cor:locality} carry over and give the
following bounds.

\begin{lemma}\label{hd:lem:locality}
    Let $G$ be a unit ball graph in $\mathbb{R}^d$ and $u \in V(G)$.
    Any vertex $v \in V(G)$ with $\dist_G(u,v) \leq t$ lies in a cell at
    $\Gamma$-distance at most $\lceil \sqrt{d}\, t \rceil$ from $C(u)$.
\end{lemma}

\begin{corollary}\label{hd:cor:locality}
    Any vertex of a certificate of an edge $\{u,v\} \in E(G)$ is contained in
    a cell at $\Gamma$-distance at most
    $\lceil \frac{\sqrt{d}}{2}\, t \rceil + \lceil \sqrt{d}\,\rceil$ from both $C(u)$
    and $C(v)$.
\end{corollary}

\subparagraph*{Windows and shifts.}
As in $\R^2$, we localize the problem using windows, which are now
$d$-dimensional cubes of cells instead of squares.
Each window consists of a core surrounded by a padding.
The padding has to contain the certificates of all edges with an endpoint in
the core, so by \autoref{hd:cor:locality} we set its width to
$$
p_d \coloneqq \left\lceil \frac{\sqrt{d}}{2}\, t \right\rceil + \lceil \sqrt{d}\,\rceil.
$$
Additionally, we set
\[
    w_d \coloneqq \left\lceil \frac{12\, d\, p_d}{\epsilon} \right\rceil.
\]

In particular, we have $2p_d \leq w_d$.
The choice of $w_d$ will be justified in \autoref{hd:lem:baker} below.

With these two parameters, the definitions of cores and windows extend
directly to $\mathbb{R}^d$.
A core is a cube of $w_d \times \dots \times w_d$ cells, and its window is
obtained by adding $p_d$ layers of cells on both sides in every coordinate.
Formally, for $\mathbf{i} \in \mathbb{Z}^d$, the core with corner cell
$C_{\mathbf{i}}$ is
\[
    K(\mathbf{i}) \coloneqq
    \bigl\{ C_{\mathbf{r}} : \mathbf{r} \in \mathbb{Z}^d \text{ and } i_j \leq r_j \leq i_j + w_d - 1 \text{ for every } j \in [d] \bigr\},
\]
and its window is
\[
    W(\mathbf{i}) \coloneqq
    \bigl\{ C_{\mathbf{r}} : \mathbf{r} \in \mathbb{Z}^d \text{ and } i_j - p_d \leq r_j \leq i_j + w_d - 1 + p_d \text{ for every } j \in [d] \bigr\}.
\]
Thus, every window therefore consists of
\[
    Q_d \coloneqq (w_d + 2p_d)^d
\]
cells.
A shift is now a tuple $\mathbf{a} \in \{0, \dots, w_d-1\}^d$, and the
corresponding family of windows is
$\mathcal{W}(\mathbf{a}) \coloneqq \{ W(\mathbf{a} + w_d\mathbf{m}) : \mathbf{m} \in \mathbb{Z}^d \text{ and } K(\mathbf{a} + w_d\mathbf{m})\cap V(G) \neq \emptyset \}$.
Hence, there are $(w_d)^d$ distinct shifts, and the cores $K(\mathbf{a} + w_d\mathbf{m})$ with $\mathbf{m} \in \mathbb{Z}^d$ still
partition~$\Gamma$.
As in $\R^2$ (\autoref{sec:shifted-window-families}), each family consists of at most $n$ active windows and can be computed in polynomial time.

In $\R^2$, every cell belonged to exactly one core, and in addition, it
could lie in the paddings of the neighbouring windows in the first coordinate,
the second coordinate, or both, which gave at most four windows in total.
In $\mathbb{R}^d$, this can happen independently in each of the $d$
coordinates.
Since $2p_d \leq w_d$, in each coordinate a cell is within distance $p_d$ of at most
one boundary of its core.
So it can lie in the padding of at most one neighbouring window per coordinate.
This gives at most $2^d$ windows, and thus the following analogue of \autoref{algm:obs:overlap}.

\begin{lemma}\label{hd:lem:overlap}
    For every shift $\mathbf{a} \in \{0, \dots, w_d-1\}^d$, every occupied cell belongs to
    exactly one window core and to at most $2^d$ windows of the family
    $\mathcal{W}(\mathbf{a})$.
\end{lemma}

Since every occupied cell still lies in the core of exactly one window of each family,
\autoref{algm:lem:feasible} holds without change, so for every family, the union
of the windows' partial $t$-spanners is a $t$-spanner of $G$.

\subparagraph*{The representative graph.}
We use the same construction of the representative graph and its star
augmentation as in $\R^2$.
The only difference lies in the bounds on the number of equivalence classes
and chosen neighbours per cell, and hence on the size of the representative
graph.
In $\R^2$, these bounds were controlled by the number of cells that can
contain neighbours of the vertices of a fixed cell.
\autoref{algm:lem:cell-neighbours} bounds this number by a case analysis that is
specific to the plane.
In $\mathbb{R}^d$, we bound it by comparing volumes instead.

\begin{lemma}\label{hd:lem:cell-neighbours}
    For every cell $C$, at most
    $N_d \coloneqq \left\lfloor \left(\frac{5\sqrt{2\pi e}}{2}\right)^{d} \right\rfloor
        = 2^{\O(d)}$
    other cells contain a neighbour of a vertex in $C$.
\end{lemma}
\begin{proof}
    Let $c$ be the centre of $C$.
    Since $C$ has diameter $2$, it is contained in the ball of radius $1$
    around $c$.
    Every cell $C'$ that contains a neighbour of a vertex in $C$ therefore
    intersects the ball of radius $3$ around $c$, and since $C'$ also has
    diameter $2$, it is contained in the ball of radius $5$ around $c$.
    The volume of this ball is $\pi^{d/2}\, 5^d/\Gamma(\frac{d}{2}+1)$, where
    $\Gamma(\cdot)$ denotes the Euler's Gamma function, and by Stirling's
    approximation $\Gamma(\frac{d}{2}+1) \geq (\frac{d}{2e})^{d/2}$, it is at
    most $(2\pi e/d)^{d/2}\, 5^d$.
    On the other hand, the cells have pairwise disjoint interiors and volume $(2/\sqrt{d})^d$
    each, so their number in this ball is at most
    \[
        \frac{(2\pi e/d)^{d/2}\, 5^d}{(2/\sqrt{d})^{d}}
        = \left(\frac{5\sqrt{2\pi e}}{2}\right)^{d}=2^{\O(d)}.
    \]
\end{proof}

All other bounds of the construction follow from $N_d$.
The stretch guarantee of the star augmentation
(\autoref{lemma:G-ast-2-2-spanner}) does not depend on the dimension, since its
proof only uses that every cell induces a clique and that equivalent vertices
have neighbours in the same cells.
In particular, the requirement $t \geq 4$ remains the same.
The following lemma collects the resulting bounds, which replace
\autoref{algm:lem:classes}, \autoref{lemma:representative-bounds}, and \autoref{lem:dense-window-soln}.



\begin{lemma}\label{hd:lem:rep-bounds}
    Let $G$ be a unit ball graph in $\mathbb{R}^d$ whose vertices lie in $c$
    cells.
    Then
    \begin{enumerate}[label=(\roman*), leftmargin=2.75em, itemsep=4pt]
        \item every cell contains vertices from at most $2^{N_d}$
              equivalence classes, and
        \item $|V(R(G))| \leq c\, (N_d+1)\, 2^{N_d}$ and
              $|E(R(G))| \leq c \cdot \gamma_d$, where $\gamma_d \coloneqq (N_d+1)^2\, 4^{N_d} + N_d\, 2^{N_d}=2^{2^{\O(d)}}$.
    \end{enumerate}
\end{lemma}
\begin{proof}
    \begin{enumerate}[label=(\roman*), leftmargin=2.5em, itemsep=4pt]
        \item The cell neighbourhood of a vertex in a cell $C$ is a subset of
         at most $N_d$ cells given by~\autoref{hd:lem:cell-neighbours}, so there are at
        most $2^{N_d}$ possible cell neighbourhoods, and hence at most
        $2^{N_d}$ equivalence classes in $C$.
        \item We count as in the proof of \autoref{lemma:representative-bounds}.
        By (i) and \autoref{hd:lem:cell-neighbours}, a cell contains at most
        $2^{N_d}$ representatives and at most $N_d\cdot 2^{N_d}$ chosen neighbours
        of representatives in other cells.
        This gives at most $(N_d+1)\, 2^{N_d}$ vertices of $R(G)$ per cell, and
        hence at most $(N_d+1)^2\, 4^{N_d}$ edges between them, plus at most
        $N_d\, 2^{N_d}$ edges from the representatives of the cell to their
        chosen neighbours, that is, at most $\gamma_d$ edges per cell.
    \end{enumerate}
\end{proof}

The bound on the representative graph directly gives the analogue of
\autoref{lem:dense-window-soln}, which is the only part of the construction that
is used in the analysis.

\begin{lemma}\label{hd:lem:window-spanner}
    For every window $W$ with $c$ cells and every $t \geq 4$, there exists a
    partial $t$-spanner $H$ of $W$ with
    $|E(H)| \leq \mathrm{OPT}(W) + \gamma_d \cdot c$, which can be
    constructed in polynomial time.
\end{lemma}


\subparagraph*{The existential statement in $\mathbb{R}^d$.}
\autoref{thm:dense-spanner} extends to $\mathbb{R}^d$ in the same way.
As in $\R^2$, a \emph{bounding box} of a unit ball graph $G$ is an axis-parallel box that contains all vertices of $G$ and whose side lengths are at least $2$.
The proof of \autoref{thm:dense-spanner}, with \autoref{hd:lem:rep-bounds} instead of \autoref{lemma:representative-bounds}, shows that every $n$-vertex unit ball graph $G$ in $\mathbb{R}^d$ whose vertices lie in $c$ cells has a subgraph $H$ with $|E(H)| \leq n + \gamma_d \cdot c$ and $\dist_H(u,v) \leq \lceil \frac{3}{2}\dist_G(u,v) \rceil + 2$ for all distinct $u,v \in V(G)$.
In particular, $H$ is a $4$-spanner of $G$, and an $(\alpha,\beta)$-spanner for all integers $\alpha \geq 2$ and $\beta \geq 0$ with $\alpha+\beta \geq 4$.
Since an interval of length $a \geq 2$ meets at most $a\sqrt{d}/2 + 2 \leq (1+\sqrt{d}/2)\,a$ layers of cells of side length $2/\sqrt{d}$, a bounding box of volume $h$ meets at most $(1+\sqrt{d}/2)^d\, h$ cells, and hence $|E(H)| \leq n + (1+\sqrt{d}/2)^d\, \gamma_d \cdot h = n + \O(h)$. 


\subparagraph*{Analysis.}
With all ingredients extended to $\mathbb{R}^d$, we can now analyse the
extended algorithm.
The algorithm \texttt{Approx-Spanner} remains the same, except that it
iterates over the $(w_d)^d$ shifts $\mathbf{a} \in \{0, \dots, w_d-1\}^d$, uses
\autoref{hd:lem:window-spanner} for dense windows, and uses the parameters $p_d$,
$w_d$, and $Q_d$ defined above together with the threshold
\[
    f_d \coloneqq \left\lceil \frac{2^{d+2} \cdot \gamma_d \cdot Q_d}{\epsilon} \right\rceil
\]
between sparse and dense windows.
As in $\R^2$, let $H_{\mathbf{a}}$ be the union of the window solutions of
$\mathcal{W}(\mathbf{a})$.
It is a $t$-spanner of $G$ by \autoref{algm:lem:correctness}, which holds without
change by \autoref{hd:lem:window-spanner}.
As in $\R^2$, the analysis bounds two error terms, the additive cost of the
dense windows, which is charged to their vertices, and the overlap of the
windows across shifts, which is controlled by averaging over the shifts.

The following lemma replaces \autoref{algm:lem:cost} concerning the first error term.

\begin{lemma}\label{hd:lem:cost}
    For every shift $\mathbf{a} \in \{0, \dots, w_d-1\}^d$,
    \[
        |E(H_{\mathbf{a}})|
        \leq \sum_{W \in \mathcal{W}(\mathbf{a})} \mathrm{OPT}(W)
        + \frac{\epsilon}{2}\, \mathrm{OPT}(G).
    \]
\end{lemma}
\begin{proof}
    Sparse windows are solved optimally, and by
    \autoref{hd:lem:window-spanner}, the solution of a dense window $W$ has at most
    $\gamma_d Q_d$ more edges than $\mathrm{OPT}(W)$.
    By definition, we have
    $\gamma_d Q_d \leq \frac{\epsilon}{2^{d+2}} f_d $ 
    and since $|V_W| > f_d$ for dense windows, it holds that
    $\gamma_d Q_d < \frac{\epsilon}{2^{d+2}} |V_W|$.
    By \autoref{hd:lem:overlap}, every vertex belongs to at most $2^d$ windows of
    $\mathcal{W}(\mathbf{a})$, so the total additional cost of the dense
    windows is at most
    $\frac{\epsilon}{2^{d+2}} \cdot 2^d n = \frac{\epsilon}{4} n$.
    As in the proof of \autoref{algm:lem:cost}, we have
    $n \leq 2\, \mathrm{OPT}(G)$, which gives the claim.
\end{proof}

For the second error term, the next lemma replaces \autoref{algm:lem:baker}.
\begin{lemma}\label{hd:lem:baker}
    Let $0 < \epsilon \leq 1$.
    There exists a shift $\mathbf{a}^* \in \{0, \dots, w_d-1\}^d$ such that
    \[
        \sum_{W \in \mathcal{W}(\mathbf{a}^*)} |E(H^*[V_W])|
        \leq \left(1 + \frac{\epsilon}{2}\right) \mathrm{OPT}(G).
    \]
\end{lemma}
\begin{proof}
    As in the proof of \autoref{algm:lem:baker}, every edge of $H^*$ is
    counted in at most $Q_d$ windows over all $(w_d)^d$ shifts, so some shift
    $\mathbf{a}^*$ satisfies the claimed inequality with the factor
    $Q_d/(w_d)^d$ instead of $1 + \epsilon/2$.
    By the choice of $w_d$, we have $2p_d/w_d \leq \epsilon/(6d)$.
    Using $1 + x \leq e^x$ and $e^x \leq 1 + 2x$ for $x \in [0,1]$, we obtain
    \[
        \frac{Q_d}{(w_d)^d}
        \leq \left(1 + \frac{\epsilon}{6d}\right)^{d}
        \leq e^{\epsilon/6}
        \leq 1 + \frac{\epsilon}{3}
        \leq 1 + \frac{\epsilon}{2}. \qedhere
    \]
\end{proof}
We now combine these bounds to show the extension of \autoref{thm:main} to unit ball graphs, formalized in the following statement. 

\begin{restatable}{theorem}{mainthmhighdim}
\label{thm:main-d}
    For every fixed integer $d \geq 2$ and every integer $t \geq 4$,
    \textsc{Minimum $t$-Spanner} on unit ball graphs in $\mathbb{R}^d$ given by
    their geometric representation admits an EPTAS.
    More precisely, there is an algorithm that, given a multiset
    $V \subset \mathbb{R}^d$ of $n$ points, an integer $t \geq 4$, and a real
    number $\epsilon > 0$, computes a $t$-spanner $H$ of the unit ball graph $G$
    of $V$ with $|E(H)| \leq (1+\epsilon) \cdot \mathrm{OPT}_t(G)$ in time
    $2^{2^{2^{\O(d)}} \cdot t^{2d}/\epsilon^{2d+2}} \cdot n^{\O(1)}$.
\end{restatable}

\begin{proof}
    By \autoref{algm:lem:correctness}, every graph $H_{\mathbf{a}}$ is a
    $t$-spanner of $G$.
    Let $\mathbf{a}^*$ be the shift of \autoref{hd:lem:baker}.
    By \autoref{algm:lem:restriction}, which holds without change since the
    padding contains all certificates of the covered edges
    (\autoref{hd:cor:locality}), we have
    $\mathrm{OPT}(W) \leq |E(H^*[V_W])|$ for every window $W$.
    Hence,
    $\sum_{W \in \mathcal{W}(\mathbf{a}^*)} \mathrm{OPT}(W) \leq (1 + \frac{\epsilon}{2})\, \mathrm{OPT}(G)$,
    and \autoref{hd:lem:cost} gives
    $|E(H_{\mathbf{a}^*})| \leq (1+\epsilon)\, \mathrm{OPT}(G)$.

    It remains to bound the running time, as in \autoref{algm:lem:running-time}.
    Recall that $f_d = \lceil 2^{d+2} \gamma_d Q_d/\epsilon \rceil$.
    Since $p_d = \O(\sqrt{d}\, t)$ and $w_d = \O(d\, p_d/\epsilon) = \O(d^{3/2}\, t/\epsilon)$,
    we have $Q_d = (w_d+2p_d)^d = d^{\O(d)} \cdot t^d/\epsilon^d$, and hence, by
    \autoref{hd:lem:rep-bounds},
    \[
        f = 2^{2^{\O(d)}} \cdot \frac{t^d}{\epsilon^{d+1}},
    \]
    where the factors $2^{d+2}$ and $d^{\O(d)}$ are absorbed into $\gamma_d$.
    There are $(w_d)^d$ shifts and at most $n$ windows per shift, as the cores of a family are disjoint and each contains a vertex.
    Each sparse window is solved in time $2^{(f_d)^2} \cdot (f_d)^{\O(1)}$ by
    \autoref{algm:lem:brute}, and each dense window in time $n^{\O(1)}$ by
    \autoref{hd:lem:window-spanner}.
    Hence, the total running time is
    \[
        (w_d)^d\, n \left( 2^{(f_d)^2} (f_d)^{\O(1)} + n^{\O(1)} \right)
        = 2^{2^{2^{\O(d)}} \cdot t^{2d}/\epsilon^{2d+2}} \cdot n^{\O(1)}. \qedhere
    \]
\end{proof}

For $d = 2$, this bound coincides with the bound of \autoref{thm:main} up to the
constants hidden in the $\O$-notation.

\subparagraph*{Mixed stretch.}
The EPTAS for mixed stretch of \autoref{mix:sec} extends to unit ball graphs in
$\mathbb{R}^d$ in the same way, so \autoref{mix:thm:main} holds in
$\mathbb{R}^d$ for every fixed $d \geq 2$.
As before, its proof only uses that every cell induces a clique, that the
endpoints of an edge lie in nearby cells, and the stretch guarantee of the star
augmentation (\autoref{lemma:G-ast-2-2-spanner}), which does not depend on the
dimension.

Close pairs are handled by \autoref{mix:lem:short}, where we now run the
$d$-dimensional algorithm of this section with padding
$\lceil \frac{\sqrt{d}}{2}\, t \rceil + \lceil \sqrt{d}\, q \rceil$, and the
locality argument uses \autoref{hd:lem:locality} instead of
\autoref{algm:lem:locality}.

For the far pairs, the strips become \emph{slabs}, that is, sets of
$\delta^\Gamma_d$ consecutive layers of cells orthogonal to one of the $d$
coordinate axes, and the blocks become cubes of $(D_d)^d$ cells, where
$\delta^\Gamma_d$ and $D_d$ are chosen below.
A shift is now a tuple in $\{0, \dots, D_d + \delta^\Gamma_d - 1\}^d$.
Since the endpoints of an edge may now lie in cells at $\Gamma$-distance
$\lceil \sqrt{d}\,\rceil$ instead of $2$ (\autoref{hd:obs:cell-dist}), the slabs
have to be wider, so that a path crossing a slab still has $\delta + 1$
consecutive vertices inside it.
We therefore set
\[
    \delta^\Gamma_d \coloneqq \lceil \sqrt{d}\,\rceil\,(\delta + 1),
    \qquad
    D_d \coloneqq \left\lceil \frac{8\, d\, \delta^\Gamma_d\, \gamma_d}{\epsilon} \right\rceil,
    \qquad
    q_d \coloneqq 2\,\bigl(D_d + 2\lceil \sqrt{d}\,\rceil\,\delta\bigr)^d,
\]
and keep $\delta = 2\beta + 5$.
For $d = 2$, these are exactly the parameters of \eqref{mix:eq:params}.
With these parameters, the proof of \autoref{mix:lem:long-paths} carries over,
since all vertices of a shortest path that does not contain $\delta + 1$
consecutive slab vertices lie in one block together with the
$\lceil \sqrt{d}\,\rceil\,\delta$ layers of cells around it, that is, in a cube
of $(D_d + 2\lceil \sqrt{d}\,\rceil\,\delta)^d$ cells.
In the proof of \autoref{mix:lem:strip-cost}, a fixed cell lies in a slab for at
most a $d\,\delta^\Gamma_d/(D_d + \delta^\Gamma_d)$ fraction of the shifts, by
a union bound over the $d$ coordinates, and the representative graph has at
most $\gamma_d$ edges per cell by \autoref{hd:lem:rep-bounds}.
By the choice of $D_d$, the slab solution of a suitable shift therefore has at
most $\frac{\epsilon}{2}\, \mathrm{OPT}_{\alpha,\beta}(G)$ edges.
Finally, \autoref{mix:lem:strip-route}, the saving \eqref{mix:eq:saving}, and
the induction of \autoref{mix:lem:global} do not depend on the dimension.

Since $q_d$, and hence $t = \alpha q_d + \beta$, grows exponentially in $d$,
the running time depends heavily on $d$, but it is still of the form
$f(\alpha, \beta, \epsilon, d) \cdot n^{\O(1)}$ for a computable function $f$,
which gives an EPTAS for every fixed dimension.
We bound this running time explicitly, together with the extension to fat objects, at the end of this section.

\medskip
Finally, the only geometric properties used so far are that every cell
induces a clique and that the endpoints of an edge lie in cells at bounded
$\Gamma$-distance.
Both properties also hold for objects other than unit balls, as long as they
are fat and of similar size.

\vspace{-.5em}
\subparagraph*{Similarly sized fat objects.}
The same approach applies to intersection graphs of similarly sized
fat objects in $\mathbb{R}^d$, that is, of closed objects that each contain a
ball of radius $r$ and are contained in a ball of radius $R$, for fixed
$0 < r \leq R$.
We assume that the centre of the inner ball of every object is given and that
the intersection of two objects can be tested in polynomial time, and, as for
$d$, we treat $R/r$ as a constant.
We assign each object $u$ to the cell containing the centre $c(u)$ of its inner
ball, and use cubes of side length $2r/\sqrt{d}$ as cells.
Two objects in the same cell then have intersecting inner balls, so every cell
still induces a clique.
Since the inner ball of an object lies in its outer ball, the two centres are
at distance at most $R - r$, and the outer balls of two intersecting objects
have centres at distance at most $2R$.
Hence $|c(u) - c(v)| \leq 4R - 2r$ for every edge $\{u,v\}$, and the factor $\sqrt{d}$ in \autoref{hd:obs:cell-dist}, \autoref{hd:lem:locality}, \autoref{hd:cor:locality}, in the padding, and in the slab width $\delta^\Gamma_d$ for mixed stretch becomes $(2R - r)\sqrt{d}/r$.
In the proof of \autoref{hd:lem:cell-neighbours}, all relevant cells lie in a ball
of radius $5R$, which gives
$N_d \leq \bigl(\frac{5R}{r} \cdot \frac{\sqrt{2\pi e}}{2}\bigr)^d$.
All remaining arguments, including those for mixed stretch, are unchanged, and
for $r = R = 1$ we recover the bounds for unit ball graphs.
Thus, both EPTASes extend to similarly sized fat objects, with constants that
depend on $d$ and $R/r$.
The existential statement (\autoref{thm:dense-spanner}) extends as well.
Here, a {\em bounding box} is an axis-parallel box that contains the inner-ball centres of all objects and whose side lengths are at least $2r$, the diameter of the inner balls.
An interval of length $a \geq 2r$ meets at most $a\sqrt{d}/(2r) + 2 \leq (1+\sqrt{d}/2)\,a/r$ layers of cells of side length $2r/\sqrt{d}$, so a bounding box of volume $h$ meets at most $(1+\sqrt{d}/2)^d\, h/r^d$ cells.
Hence every intersection graph of $n$ similarly sized fat objects with a bounding box of volume $h$ has a $4$-spanner with at most $n + \O(h/r^d)$ edges, where the constant in $\O(\cdot)$ depends on $d$ and $R/r$. 
For $r = R = 1$, this is the bound for unit ball graphs.

As a corollary of all extensions described in this section, we obtain the results of \autoref{thm:dense-spanner-ext} and \autoref{thm:main-ext}, restated next for convenience.
\allextthm*

\subparagraph*{Running time of \autoref{thm:main-ext}.}
We now bound the running time of the algorithm for \textsc{Minimum $(\alpha,\beta)$-Spanner} on intersection graphs of $(r,R)$-fat objects in $\mathbb{R}^d$. Let $\rho \coloneqq R/r$.
By the bound on $N_d$ above, we have $N_d = (\O(\rho))^d$, and hence $\gamma_d = 2^{(\O(\rho))^d}$ by \autoref{hd:lem:rep-bounds}.
Moreover, the endpoints of an edge now lie in cells at $\Gamma$-distance $\O(\sqrt{d}\,\rho)$, so the padding and the slab width $\delta^\Gamma_d$ grow by a factor $\O(\rho)$.
All factors that depend only on $d$ and $\rho$ are at most $\gamma_d$, so they are absorbed into terms of the form $2^{(\O(\rho))^d}$.

For the far pairs, we have $\delta^\Gamma_d = \O(\sqrt{d}\,\rho\,(\beta+1))$ and $D_d = \O(d\,\delta^\Gamma_d\,\gamma_d/\epsilon) = 2^{(\O(\rho))^d}\cdot(\beta+1)/\epsilon$.
The algorithm tries all $(D_d+\delta^\Gamma_d)^d$ shifts of the slabs, and constructs the slab solution of each shift in polynomial time, which takes $2^{(\O(\rho))^d}\cdot\bigl((\beta+1)/\epsilon\bigr)^d\cdot n^{\O(1)}$ time in total.

For the close pairs, we have $q_d = \O(D_d)^d = 2^{(\O(\rho))^d}\cdot(\beta+1)^d/\epsilon^d$, and hence the maximum number of edges of a certificate of a close pair is
\[
    L \coloneqq \alpha q_d + \beta = 2^{(\O(\rho))^d}\cdot\frac{\alpha\,(\beta+1)^d}{\epsilon^d}.
\]

The close pairs are handled by the algorithm of \autoref{thm:main-d} with $L$ in place of $t$ and accuracy $\epsilon/2$. Its padding $\lceil \frac{\sqrt{d}}{2} L\rceil + \lceil \sqrt{d}\, q_d\rceil$ has an extra term compared with \autoref{thm:main-d}, but since $q_d \leq L$, it is still $\O(\sqrt{d}\,\rho\,L)$, so the analysis of \autoref{thm:main-d} applies with $L$ in place of $t$.
As in the proof of \autoref{thm:main-d}, the threshold between sparse and dense windows is
\[
    f_d = 2^{(\O(\rho))^d}\cdot\frac{L^d}{\epsilon^{d+1}} = 2^{(\O(\rho))^d}\cdot\frac{\alpha^d\,(\beta+1)^{d^2}}{\epsilon^{d^2+d+1}},
\]
and the running time is dominated by solving the sparse windows exhaustively, which takes
\[
    2^{\O(f_d^2)}\cdot n^{\O(1)} = 2^{\,2^{(\O(\rho))^d}\cdot\,\alpha^{2d}\,(\beta+1)^{2d^2}/\epsilon^{2d^2+2d+2}}\cdot n^{\O(1)}
\]
time.
This dominates the running time for the far pairs, so the total running time is $2^{\poly_{d,r,R}(\alpha,\beta,1/\epsilon)}\cdot n^{\O(1)}$, as claimed in \autoref{thm:main-ext}.
For $d=2$ and $r=R$, it is $2^{\O(\alpha^4(\beta+1)^8/\epsilon^{14})}\cdot n^{\O(1)}$, which is the bound of \autoref{mix:thm:main}.

\densethmext*

\section{NP-hardness of \textsc{Minimum} $2$-\textsc{Spanner} on UDG}\label{sec:hardness}

In this section, we establish the NP-hardness of \textsc{Minimum $2$-spanner} on unit disk graphs.

\thmhard*

\begin{proof}
It is easy to see that \textsc{Minimum $2$-spanner} is in NP. Let us prove that the problem is NP-hard.
We reduce from \textsc{Vertex Cover}, that is NP-hard on subcubic triangle-free unit disk graphs with no isolated vertices, even when a geometric representation is supplied as part of the input~\cite{clark1990unit}.
Actually, it is only stated in~\cite{clark1990unit} that \textsc{Vertex Cover} is NP-hard on unit disk graphs, but it is very easy to see that their construction is subcubic, triangle-free, isolated-vertex-free, and it is constructed along with a geometric representation.

Let $G$ be a unit disk graph given with its geometric representation that is subcubic, triangle-free and isolated-vertex-free.
Let $G'$ be the strong product of $G$ and $K_2$.
Concretely, each vertex $v$ becomes two adjacent twins $v_0$ and $v_1$, where $\{v_0, v_1\}$ is called the \emph{internal edge} of $v$,
and each edge $\{u,v\}$ becomes all four edges between $\{u_0, u_1\}$ and
$\{v_0, v_1\}$, called \emph{cross edges} of $\{u,v\}$.
The four vertices $u_0, u_1, v_0, v_1$ induce a $K_4$, the \emph{edge gadget} of $\{u,v\}$ (cf. \autoref{fig:gadget-a}).
Note that cross edges of distinct edge gadgets are disjoint, while the internal edge of $v$ is
contained in the edge gadget of $\{u,v\}$ for each $u$ adjacent to $v$. 

\begin{figure}[ht]
    \centering
    \begin{subfigure}[b]{0.4\textwidth}
        \centering
        \includegraphics[]{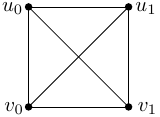}
        \caption{Edge gadget in $G'$}
        \label{fig:gadget-a}
    \end{subfigure}
    \hfill
    \begin{subfigure}[b]{0.4\textwidth}
        \centering
        \includegraphics[]{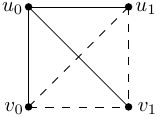}
        \caption{Star if $u \in C$}
        \label{fig:gadget-b}
    \end{subfigure}
\caption{The edge gadget and the star of $\{u,v\}$ in \autoref{lem:identity}.
}
\label{fig:gadget}
\end{figure}

\Needspace{4\baselineskip}
\begin{claim}
    $G'$ is a unit disk graph of maximum degree seven.
\end{claim}

\begin{cproof}
Let $V=\{p_v\mid v\in V(G)\}\subset\mathbb{R}^2$ be the multiset of points of the geometric representation of $G$.
To see that $G'$ is a unit disk graph, it suffices to take as its geometric representation the set with points $p_{v_0}=p_{v_1}=p_v$ for each $v\in V(G)$.
Given that $G$ is subcubic, the degree of a vertex in $G'$ is at most $1+2\cdot 3=7$.
\end{cproof}

Recall that $\OPT_2(G)$ is the minimum number of edges of a 2-spanner of $G$.
To obtain the desired hardness result, it thus suffices to prove the following.

\begin{claim}\label{lem:identity}
If $G$ is a triangle-free graph without isolated vertices of vertex cover number $\tau(G)$, then
\[
  \OPT_2(G') = 2\,|E(G)| + \tau(G).
\]
\end{claim}

\begin{cproof}
Let $m=|E(G)|$.
    
\subparagraph{Upper bound.} Let $C$ be a minimum vertex cover of $G$. 
For each edge $\{u,v\}$ of $G$, 
we pick an arbitrary endpoint in $C$, say $u$. 
We call \emph{star of $\{u,v\}$} the star centred at $u_0$ with edges the internal edge $\{u_0,u_1\}$ and the cross edges $\{u_0,v_0\}$ and $\{u_0,v_1\}$ (cf. \autoref{fig:gadget-b}). 
The star of $\{u,v\}$ is a 2-spanner of the edge gadget of $\{u,v\}$.
Let $H$ be the union of the stars of all edges of $G$.
Because $G$ has
no isolated vertices, every edge of $G'$ lies in some gadget. 
Thus, by \autoref{algm:lem:edgewise}, $H$ is a 2-spanner of $G'$ with $2m + |C| = 2m + \tau(G)$ edges.

\subparagraph{Lower bound.}
Let $H$ be any 2-spanner of $G'$, and let $S$ be the set of all vertices of $G$ whose internal edge is in $H$.

Let us first argue that the certificate in $H$ of a cross edge of some edge $\{u,v\}\in E(G)$ must stay inside the gadget of $\{u,v\}$.
Indeed, a 2-edge path from a twin of $u$ to a twin of $v$ outside the gadget
would pass through a twin of some third vertex $w$ adjacent to both $u$ and $v$.
Then $u, v, w$ would form a triangle in $G$, which is impossible.

Two local facts follow for every gadget $\{u,v\}$.
\begin{enumerate}[label=(\roman*)]
  \item \textbf{$H$ contains at least two cross edges of $\{u,v\}$.}
  With none, no cross edge has a certificate inside the gadget. Suppose
  $H$ keeps exactly one, $\{u_i,v_j\}$. The opposite pair $u_{1-i}, v_{1-j}$ could
  only be joined through $u_i$ or $v_j$, and each 2-edge path requires a second cross
  edge ($\{u_i,v_{1-j}\}$ or $\{u_{1-i},v_j\}$). Any path that uses only $\{u_i,v_j\}$ needs
  both internal edges as well and has length three.
  \item \textbf{If neither $u$ nor $v$ is in $S$, then $H$ contains all four cross
  edges of $\{u,v\}$.}
  Indeed, a missing cross edge $\{u_i,v_j\}$ could only be replaced through $u_{1-i}$ or
  $v_{1-j}$, and each 2-edge path uses an internal edge that $H$ does not contain.
\end{enumerate}

Let $q$ be the number of edges of $G$ with neither endpoint in $S$. Since
cross-edge sets of distinct edge gadgets are disjoint, summing the bounds over all gadgets and adding
the internal edges in $S$ gives
\[
  |E(H)| \;\ge\; |S| + 2(m - q) + 4q \;=\; 2m + |S| + 2q.
\]
Adding one endpoint of each of the $q$ uncovered edges to $S$ yields a vertex
cover of $G$. Therefore
\[
  \tau(G) \;\le\; |S| + q \;\le\; |S| + 2q \;\le\; |E(H)| - 2m.
\]
Minimizing over $H$ and combining with the upper bound proves the identity.
\end{cproof}
\end{proof}

\section{Conclusion}

In this paper, we initiate a study of the complexity of \probspan on unit disk graphs and beyond.
In particular, we provide an EPTAS for any fixed $t\ge4$, and more generally $(\alpha,\beta)$ stretch such that $\alpha+\beta\ge 4$ with $\alpha\ge2$.
This leads to two natural open questions.

Given that we provide EPTASes that depend exponentially on $t$, the first open question is whether \probspan is APX-hard when $t$ is part of the input. 

The second one is whether a similar EPTAS holds for the remaining stretches that are $(1,\beta)$ for any $\beta$ or $(\alpha,\beta)$ for $\alpha+\beta\le 3$.
The reason we cannot handle those stretches is that our spanner $H$ for a dense graph $G$ is such that any two vertices at distance at most $d$ in $G$ are at distance at most $\left\lceil \tfrac{3}{2}d \right\rceil + 2$ in $H$ (\autoref{lemma:G-ast-2-2-spanner}), and that this bound is tight. Any improvement using our technique would thus require finding a better spanner, preferably with no additive stretch.

\newpage
\bibliographystyle{plainurl}
\bibliography{biblio}

\section*{AI statement}

The main theorem of this paper, that is \autoref{thm:main}, as well as the extensions to higher dimensions and fat objects, were found during an intensive 2-week research visit on a blackboard followed by more online meetings, without any AI involved.
We additionally had found partial results concerning the extension to mixed stretch, but later decided to supply an AI with some initial ideas (separating long and short paths and apply our results on short ones) to see whether it could come up with a more complete result. 
The initial idea for the NP-hardness proof was derived from interactions with an AI. 
In both cases, we simplified and adapted the AI output, and the write-up is our own.
AI has moreover been used by some of the authors to help with some polishing, but those parts were repolished by humans afterwards.
We take full responsibility for everything that is written or drawn in the paper.



\end{document}